\documentclass[
  aps,
  pre,
  twocolumn,
  superscriptaddress,
  showpacs,
  longbibliography
]{revtex4-2}

\usepackage{graphicx}
\usepackage{dcolumn}
\usepackage{bm}
\usepackage{hyperref}
\usepackage{siunitx}
\usepackage{xcolor}
\usepackage{amsmath}

\begin{document}

\title{Orientation Locking and Anomalous Persistence of Autochemotactic Particles}

\author{Nihal Mhiriz}
\email{nihal.mhiriz@univ-grenoble-alpes.fr}
\affiliation{Laboratory of Condensed Matter and Interdisciplinary Sciences,
URL-CNRST, Mohammed V University, Rabat, Morocco}
\affiliation{University of Grenoble Alpes, CNRS, LIPhy, F-38000 Grenoble, France}

\author{Philippe Peyla}
\email{philippe.peyla@univ-grenoble-alpes.fr}
\affiliation{University of Grenoble Alpes, CNRS, LIPhy, F-38000 Grenoble, France}

\author{Hamid Ez-Zahraouy}
\affiliation{Laboratory of Condensed Matter and Interdisciplinary Sciences,
URL-CNRST, Mohammed V University, Rabat, Morocco}

\author{Chaouqi Misbah}
\affiliation{University of Grenoble Alpes, CNRS, LIPhy, F-38000 Grenoble, France}
\author{Alexander Farutin}
\email{alexander.farutin@univ-grenoble-alpes.fr}
\affiliation{University of Grenoble Alpes, CNRS, LIPhy, F-38000 Grenoble, France}

\begin{abstract}
Many motile microorganisms and synthetic microswimmers emit chemicals to which they themselves respond, so that their motion is guided by a field that encodes their own past trajectory.
Such chemical self-interactions endow the orientational dynamics with long-term memory, yet how this memory alters the persistence of a self-propelled particle remains poorly understood.
Here, we investigate numerically and analytically the dynamics of a single autochemotactic particle moving at a constant intrinsic speed in an unbounded two-dimensional domain.
We demonstrate that chemical memory can induce a remarkable regime of anomalous persistence, in which the particle maintains an almost straight trajectory over timescales that exceed its intrinsic orientational persistence time by several orders of magnitude.
We derive the exact expression of the linearized memory kernel that describes this almost-straight motion, showing that its quasi-singular nature explains the observed anomalous persistence.
The linearized model shows good agreement with the numerical solution of the full non-linear problem, reproducing the main features of the observed dynamics.
 Our results reveal a mechanism for enhanced directional persistence arising from self-generated chemical memory, demonstrating how delayed self-interactions can profoundly modify the transport properties of active particles.
\end{abstract}

\maketitle

\section{INTRODUCTION}

Many living organisms rely on directed locomotion in their basic biological functions, such as finding a more favorable environment or engaging in social interactions \cite{Berg2004,Vicsek2012}.
At the microscale, the motility of bacteria, algae, or some cells in multicellular organisms plays a crucial role in many biological, physiological, or pathological processes \cite{Elgeti2015,Bechinger2016}.
Various artificial motile micro-particles\cite{Moran2017,Michelin2023} have been developed to mimic the locomotion of living cells and for potential applications in targeted drug delivery, environmental remediation, and microscale cargo transport. In particular, catalytic nanomotors provide an experimental example of artificial self-propulsion, while theoretical and computational models offer a framework for understanding the dynamics of active particles in complex environments \cite{Paxton2004,Bechinger2016,Shaebani2020}.
Regardless of the self-propulsion mechanism, the efficiency with which the desired goal is reached hinges on the ability of the moving agent to choose and maintain the direction of its motion.
Chemotaxis, the ability to bias the motion towards (positive chemotaxis) or away from (negative chemotaxis) regions of high chemical concentration, is prominent among mechanisms serving this purpose in living\cite{Berg1977,Bray2001,Zhao2013,Kranz2016,Ziepke2022} and artificial\cite{Izri2014,Liebchen2018,Suda2021,Gouiller2021,Yang2024,Gou2025} active matter.


When the chemical species being tracked is one of those that the organism itself produces or consumes, the resulting feedback loop is called autochemotaxis\cite{insall2022steering}, which was studied as a mechanism of communication between individuals\cite{meyer2023alignment}, observed notably in the social amoeba \textit{Dictyostelium discoideum} and in several bacterial species that aggregate through self-secreted attractants \cite{Bray2001,Kranz2016}.
In {\it Pseudomonas aeruginosa}, cells secrete exopolysaccharide (Psl) trails that guide the motion of later cells and promote microcolony formation ~\cite{Zhao2013}.
Kranz et al.~\cite{Kranz2016} modeled the resulting single-cell dynamics and showed that interaction with a self-deposited trail drives a transition from diffusive reorientation to trapped, spiraling trajectories as the coupling strength increases. Gelimson et al.~\cite{Gelimson2016} extended this description to the collective self-organization of a bacterial population.
Beyond biological systems, autochemotactic feedback is also relevant for synthetic active matter, where chemically active droplets or colloids can avoid, follow, or become trapped by chemical trails \cite{Jin2017,hokmabad2021emergence,Kruger2016,Hokmabad2022}.
In synthetic self-propelled colloids, a crossover from directed motion at short times to enhanced diffusion at long times has been observed experimentally \cite{Howse2007}.
For a single motile particle, autochemotaxis was shown to modify the efficiency of space exploration, either decreasing or increasing the long-term diffusion coefficient of the particle, depending on the sign of the autochemotactic interaction \cite{Taktikos2011,Sengupta2009}.
A related trail-following model predicted a transient super-diffusive phase before the same crossover to diffusion \cite{Sengupta2009,Kranz2016}.
A recent study has shown that autochemotaxis can even lead to long-term super-diffusive behavior in low-dimensional systems \cite{BarbierChebbah2022,Romano2026}.

Autochemotaxis provides a physical mechanism for introducing memory into active motion:
Because the self-secreted field diffuses and relaxes over a finite time, the chemical gradient experienced by the particle depends on signals emitted along its past trajectory, leading to non-Markovian orientational dynamics\cite{Kranz2016,Taktikos2011,Tweedy2016}.
This idea is consistent with experimental observations of extracellular, or spatial, memory, where cells confined on micropatterned substrates leave long-lived physicochemical foot-prints that bias their subsequent trajectories \cite{dAlessandro2021}.
Long-term memory effects in non-Markovian orientational dynamics can lead to peculiar space-exploration dynamics, including sub- and super-diffusion \cite{BarbierChebbah2022,Romano2026, Kumar2010,Narinder2018}.

Memory effects are ubiquitous in motility and play an important role in the motion of a single agent and in collective dynamics:
For many organisms, self-propulsion does not occur in a single uniform manner, but alternates between distinct motility modes: the flagellated bacterium Escherichia coli intersperses straight runs with abrupt tumbles \cite{Berg1972,Saragosti2012}, and synthetic Janus swimmers have been shown to display an analogous run-tumble-like switching \cite{Anchutkin2024}.
Migrating cells can spontaneously repolarize, shifting between modes with varying speed and persistence \cite{Moldenhawer2022}, mammalian sperm switch between a chiral, actively swimming state and a hyperactive one dominated by random reorientation \cite{Zaferani2023}, and even macroscopic groups of animals, grazing sheep \cite{GomezNava2022} or schooling fish \cite{Tunstrom2013} exhibit intermittent collective motion driven by transient polarization of individuals. This diversity of motility modes shows that active transport is often controlled by memory effects, either through internal states or through interactions with the surrounding environment. The statistics of these states can strongly affect long time dynamics, leading to normal diffusion, anomalous diffusion, or even persistent ballistic motion \cite{Datta2024}.
Deterministic dynamics of autochemotactic particles can also lead to chaotic trajectories and anomalous diffusion\cite{Hu2019,hu2022}.
Understanding this feedback is therefore important for biological transport, microbial navigation, collective organization, and the design of artificial microswimmers whose trajectories can be controlled by chemical fields.

The goal of this work is to analyze how the persistence of a motile particle is modified by the memory effects introduced by auto-chemotactic interactions.
This goal is addressed by studying numerically and analytically the spatial and orientational dynamics of a two-dimensional (2D) particle undergoing persistent random walk in the presence of chemotactic self-interaction.
In comparison to previous studies, this work focuses on the intermediate-time dynamics of the self-repelled particle, revealing a regime of anomalously persistent motion: the orientation of the particle remains confined in a more or less narrow range around a spontaneously selected direction over a time interval that can exceed the intrinsic persistence time of the particle by many orders of magnitude, depending on the parameters.
As a result, the particle follows an almost straight trajectory over a long time with an effective velocity that is smaller than its intrinsic propulsion speed.
This reduction stems from the residual fluctuations of the particle orientation.
We calculate analytically the linearized memory kernel for the orientational dynamics during this quasi-straight motion, showing that the almost-singular nature of this kernel explains the anomalous persistence.
We further show that the linearized kernel alone is sufficient to quantitatively reproduce the fluctuations of the particle orientation and the mean square displacement (MSD) obtained in the direct numerical solution (DNS) of the problem.
Finally, we determine the range of parameters for which this anomalous persistence is observed.

The rest of this article is structured as follows: Section~\ref{sec:2} introduces the autochemotactic model, the dimensionless parameters, and the DNS method employed to simulate the dynamics of the particle. Section ~\ref{sec:3} presents the numerical results: representative trajectories, the orientational dynamics of the particle, and the identification of the anomalous persistence. Section ~\ref{sec:4} analyzes the angular dynamics of the particle, deriving the expressions for the fluctuations of the particle orientation that are confirmed by DNS. Section ~\ref{sec:5} explores the impact of finite chemical degradation and the cutoff time in the memory kernel. Lastly, Section ~\ref{section:conclusion} encapsulates the main conclusions and future perspectives of the study.

\section{Autochemotaxis model and numerical method}
\label{sec:2}
\subsection{Problem formulation}

\begin{figure}[!h]
    \centering
    \includegraphics[width=\linewidth]{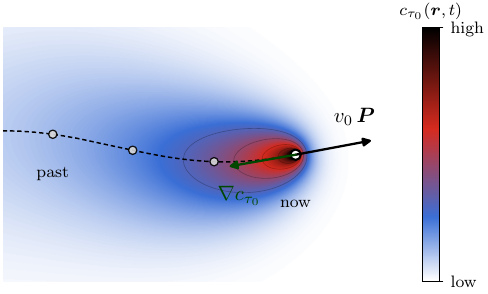}
    \caption{Schematic of a self-propelled particle in a 2D infinite domain. The particle's self-generated concentration field (color) retains a fading imprint of its past positions, rendering the field and hence the reorientation dynamics of the particle dependent on the history of its motion.}
\label{fig:1}
\end{figure}

We consider a single self-propelled particle moving at a constant intrinsic speed $v_0$ in an unbounded 2D medium (Figure~\ref{fig:1}).
The dynamics of the particle is described by its position $\mathbf r_0(t)$ and unit orientation vector $\mathbf P(t)=\cos\varphi(t)\mathbf e_x+\sin{\varphi(t)}\mathbf e_y$, where $\varphi$ is the orientation angle and $t$ is the time.
The equation of motion is written as
\begin{equation}
\dot{\mathbf{r}}_0(t) = v_0 \mathbf P(t).
\label{rdot}
\end{equation}
The orientation of the particle evolves under the combined influence of rotational diffusion and chemotactic reorientation arising from the asymmetry of the concentration field around the particle:
\begin{equation}
\dot{\varphi}(t)=\sqrt{2D_{\varphi}}\,\eta(t)+\epsilon_0C_1(t)\sin\left[\varphi^*(t)-\varphi(t)\right],
\label{2}
\end{equation}
where $D_\varphi$ is the angular diffusion coefficient, $\eta(t)$ is Gaussian white noise such that $\langle\eta(t)\eta(t')\rangle=\delta(t-t')$, $\epsilon_0$ is the chemotactic sensitivity, $C_1$ is the measure of the anisotropy of the concentration field around the particle, and $\varphi^*$ is the preferred orientation angle, as discussed below.

The particle continuously releases a chemical substance into the surrounding medium, as modeled by a point source of intensity $S_0$ at the position of the particle.
The concentration $c$ of the chemical field diffuses with the diffusion coefficient $D$ and degrades over time at a rate $\beta c$:

\begin{equation}
    \frac{\partial c(\mathbf r,t)}{\partial t} = D \nabla^2 c(\mathbf r,t) - \beta c(\mathbf r,t)+ S_0 \delta\left[\mathbf r-\mathbf r_0(t)\right].
    \label{3}
\end{equation}

The system is closed by relating the amplitude $C_1$ and the preferred orientation angle $\varphi^*$ to the gradient of the concentration field, which must be regularized since $c$ diverges at the current position of the particle:
\begin{equation}
    \label{regularized_gradient}
    \nabla c_{\tau_0}(\mathbf r_0(t),t)=C_1(t)\left[\cos\varphi^*(t)\mathbf e_x+\sin\varphi^*(t)\mathbf e_y\right].
\end{equation}
Following \cite{Taktikos2011}, the regularized concentration field $c_{\tau_0}(\mathbf r,t)$ is obtained by excluding the chemicals released in the time interval $(t-\tau_0,t)$, where $\tau_0$ is the cut-off time.
This can be conveniently stated using the Green's function of the diffusion equation (\ref{3}) \cite{Tsori2004,Grima2005}:
\begin{equation}
    \label{Green}
        c_{\tau_0}(\mathbf r,t)=\int_{\tau_0}^\infty\frac{S_0}{4\pi D\tau}\exp\left[-\frac{\left|\mathbf r-\mathbf r_0(t-\tau)\right|^2}{4D\tau}-\beta\tau\right]d\tau,
\end{equation}
whence
\begin{multline}
\label{Green2}
            \mathbf{\nabla} c_{\tau_0}[\mathbf r_0(t),t]=\\
        -\int_{\tau_0}^\infty\frac{S_0\Delta\mathbf r(\tau)}{8\pi D^2\tau^2}\exp\left[-\frac{\left|\Delta \mathbf r(\tau)\right|^2}{4D\tau}-\beta\tau\right]d\tau,
\end{multline}
where $\Delta\mathbf r(\tau)=\mathbf r_0(t)-\mathbf r_0(t-\tau).$
The system of eqs. (\ref{rdot}), (\ref{2}), (\ref{regularized_gradient}), and (\ref{Green2}) fully describes the dynamics of the particle while eliminating the need to track explicitly the evolution of the concentration field around the particle.
This formulation of the problem is non-Markovian since the dynamics of the particle depends on its full past trajectory.

The main quantities studied in this work are, first, the MSD over a time interval $\tau$, defined as
\begin{equation}
\label{MSD}
\mathrm{MSD}(\tau)=
\left\langle
\left|\Delta \mathbf r(\tau)\right|^2
\right\rangle,
\end{equation}
 and second, the mean square rotation (MSR) of the orientation vector of the particle over a time interval $\tau$, defined as
\begin{equation}
\label{MSR}
\mathrm{MSR}(\tau)
=4\left\langle
\sin^2\frac{\Delta\varphi(\tau)}{2}
\right\rangle
=2-2\left\langle\cos\left[\Delta\varphi(\tau)\right]\right\rangle,
\end{equation}
where $\Delta\varphi(\tau)=\varphi(\tau)-\varphi(0)$ is the change in the orientation angle of the particle over time $\tau$.
Here the MSR in eq. (\ref{MSR}) is defined to satisfy two important properties:
First, we have $\mathrm{MSR}(\tau)\simeq\left\langle\Delta\varphi(\tau)^2\right\rangle$ for small enough $\Delta\varphi$.
Second, the MSR is related to the self-correlation function of the particle orientation vector $\mathbf P$ as
\begin{equation}
    \label{velocity_correlation}
    \left\langle\mathbf P(0)\cdot\mathbf P(\tau)\right\rangle=\left\langle\cos\Delta\varphi(\tau)\right\rangle=1-\frac{\mathrm{MSR}(\tau)}{2},
\end{equation}
which also sets the self-correlation of the particle velocity according to eq. (\ref{rdot}).
Exploiting the Green-Kubo relation between the velocity self-correlation and the MSD, the following equality can thus be written:
\begin{equation}
    \label{MSD-MSR}
    \textrm{MSD}(\tau)=v_0^2\int_0^\tau \left[2-\textrm{MSR}(t)\right](\tau-t)dt.
\end{equation}

In the absence of chemotactic sensitivity ($\epsilon_0=0$), the orientation
undergoes free rotational diffusion and the particle performs a persistent
random walk (PRW). In this case $\langle\Delta\varphi^2(\tau)\rangle
=2D_\varphi\tau$, and the MSR and MSD take the well-known forms of
a single self-propelled particle following a persistent random walk with the analytical
prediction for Active Brownian Motion (ABM) \cite{Datta2024}:  
\begin{align}
\mathrm{MSR}_{\rm PRW}(\tau) &= 2\left[1-e^{-D_\varphi\tau}\right],
\label{eq:MSR_PRW}\\
\mathrm{MSD}_{\rm PRW}(\tau) &= \frac{2v_0^2}{D_\varphi^2}
\left[D_\varphi\tau-1+e^{-D_\varphi\tau}\right].
\label{eq:MSD_PRW}
\end{align}

\begin{figure*}
    \begin{center}
        \includegraphics[width=0.9\textwidth]{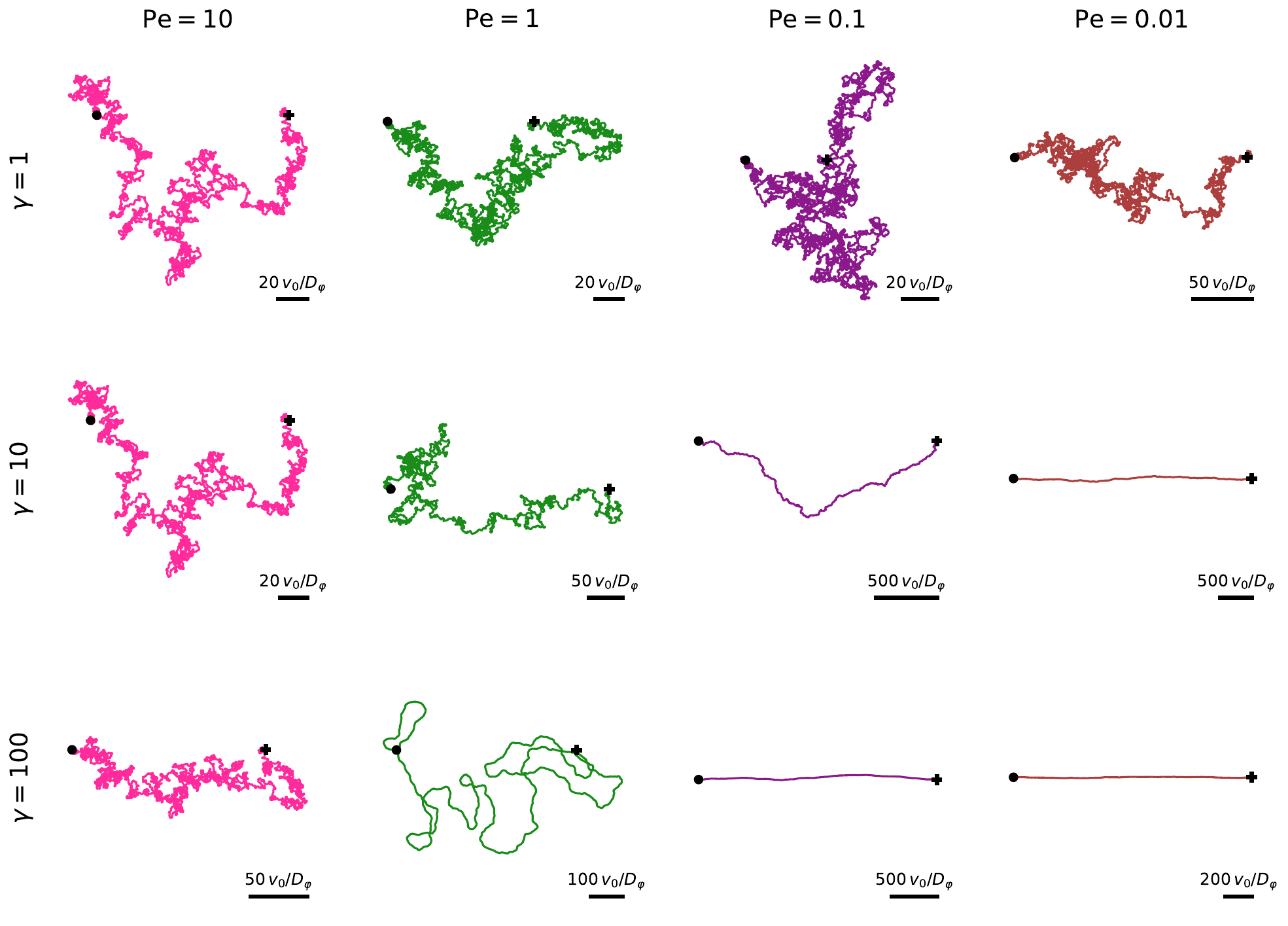}
        \caption{
            \label{fig:trajectory}
            Trajectories of an autochemotactic particle for different effective coupling strengths $\gamma$ and Péclet numbers $P_e$. The scale bars indicate distance in terms of the persistence length of the particle motion without chemotaxis. All trajectories are traced over the same time interval $4000D_\varphi^{-1}$ and are rotated to align the end-to-end vector with the $x$ axis.
        }
    \end{center}
    
\end{figure*}

\subsection{Dimensionless parameters}

There are two main dimensionless parameters in this study:
The effective coupling strength $\gamma$ is defined as
\begin{equation}
    \gamma=-\frac{\epsilon_0S_0v_0}{D^2D_\varphi}.
\end{equation}
This parameter measures the relative strength of the autochemotactic reorientation and the rotational noise terms in eq. (\ref{2}). The sign of $\gamma$ determines the nature of the feedback: for $\gamma < 0 $, the particle exhibits self-attraction, tending to move back toward the chemical field it produced in the past, whereas for $\gamma >0$, it exhibits self-repulsion, tending to move away from regions it has already visited, so that $\gamma$ controls both the intensity and the sign of the autochemotactic response.
The Péclet number $P_e$ is defined\cite{Bechinger2016} as
\begin{equation}
    P_e=\frac{v_0}{\sqrt{DD_{\varphi}}}.
\end{equation}
This parameter compares the displacement induced by self-propulsion to the characteristic spreading of the chemical field during the orientational diffusion time. A small $P_e$ indicates a regime in which the chemical field diffuses rapidly compared to the effective diffusion of the particle without chemotaxis. Conversely, a large $P_e$ corresponds to a regime in which the motion of the particle is more important than the diffusion of the chemical, leading to a more localized chemical trail. In the following, we fix $D=D_{\varphi}=1$ and $S_0=1$, while the propulsion speed $v_0$ and the chemotactic sensitivity $\epsilon_0$ are varied in order to explore the ($P_e,\gamma$) parameter space.

There are two additional non-dimensional numbers that affect the results: the non-dimensional degradation rate $\beta/D_\varphi$, which is set to 0 everywhere excluding Section \ref{subsection:beta}, and the regularization time $\tau_0D_\varphi$, which is set to 0.1 everywhere excluding Section \ref{subsection:tau0}.

For the observables, the MSD is non-dimensionalized as 
\begin{equation}
    \label{MSD2}
    \tilde{\mathrm{MSD}}=\frac{D_\varphi^2}{v_0^2}\mathrm{MSD},
\end{equation}
while the MSR is already non-dimensional.
The time is non-dimensionalized by multiplying it by $D_\varphi$.

\begin{figure*}
    \begin{center}
        \includegraphics[width=0.9\textwidth]{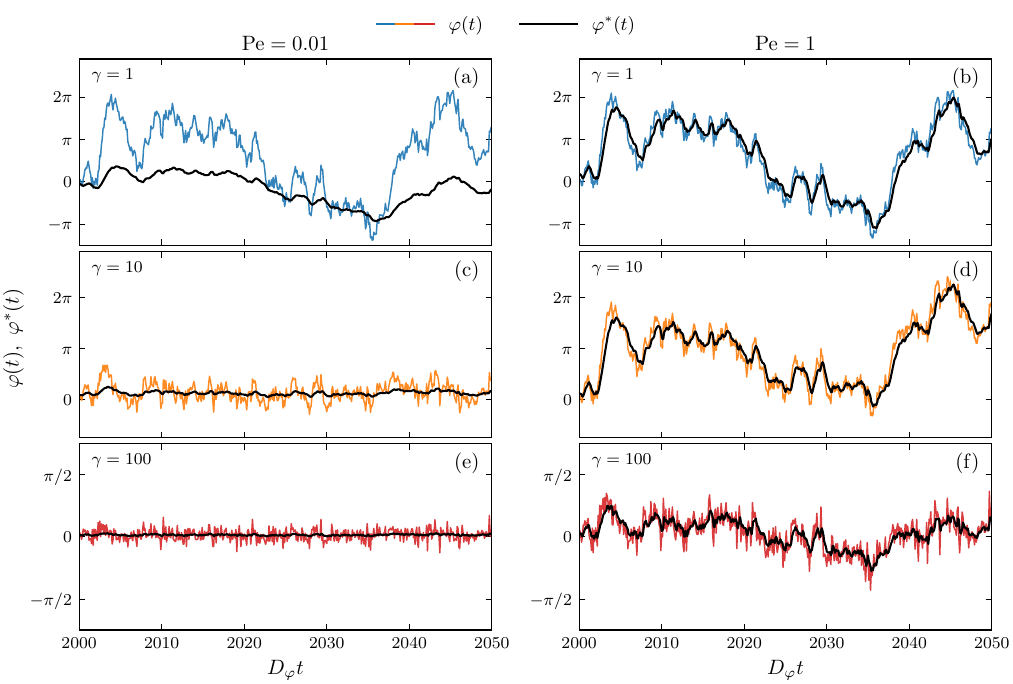}
        \caption{
            \label{fig:angle}
            The orientation angle $\varphi$ (colored curves) and the preferred orientation angle $\varphi^*$ (black curves) as a function of time (DNS).
        }
    \end{center} 
    
\end{figure*}

\subsection{DNS method}

This study relies on simulating the dynamics of the particle over time intervals that are several orders of magnitude longer than the intrinsic persistence time $D_\varphi^{-1}$ of the particle, while also resolving the random-walk dynamics of the particle on time scales shorter than $D_\varphi^{-1}$. Furthermore, the non-Markovian nature of the problem requires evaluating the integral (\ref{Green2}) over the entire past trajectory of the particle, which renders the computational cost quadratic in the number of time steps. Consequently, a straightforward DNS method would have a prohibitive computational cost despite the apparent simplicity of the problem.

The numerical problem can be separated into two parts: first, the persistent random walk biased by the chemical reorientation, given by eqs. (\ref{rdot}) and (\ref{2}), and second, the evaluation of the preferred orientation and the anisotropy of the concentration field, given by eqs. (\ref{regularized_gradient}) and (\ref{Green2}). Each of these two parts comes with its own challenges and requires careful numerical treatment as detailed in Appendix \ref{appendix::method}.
For the first part, equations (\ref{rdot}) and (\ref{2}) are locally linearized at each time step.
The linearized equations are solved analytically as an explicit formula for the probability distribution of the values of $\boldsymbol{r}$ and $\varphi$ at the end of the time step, given in Appendix \ref{appendix::orientation}.
For the second part, the precision of the numerical calculation of $\boldsymbol{\nabla} c_{\tau_0}$ in eq. (\ref{Green2}) is enhanced by using a finer mesh in the $\tau$ domain for small values of $\tau$ and the transient effects are reduced by assuming the particle to have been moving along the $x$ axis up to the initial time of the simulation, as explained in Appendix \ref{appendix::Green}.

Together, these numerical techniques allow us to use a relatively large time step $0.1D_\varphi^{-1}$ without sacrificing precision or stability of numerical calculations for all parameters explored in this work, as verified by comparing the DNS results to those obtained with significantly smaller time steps for a representative subset of the parameter space. The mean-square displacement (MSD) and mean-square rotation (MSR) are calculated from the simulated trajectories by averaging over different time origins and independent noise realizations.

\section{Results}
\label{sec:3}

We begin by examining how autochemotactic coupling influences particle trajectories. Figure ~\ref{fig:trajectory} illustrates typical trajectories for different combinations of the effective coupling strength $\gamma$ and Péclet number $P_e$. When there is no autochemotactic coupling, $\gamma=0$, the particle acts like a persistent random walker: it maintains a consistent direction over short periods but gradually loses this orientation due to the rotational noise.
For repulsive coupling ($\gamma>0$), the particle is pushed away from its own trail, which reduces the fluctuations of the orientation of the particle.
This self-repulsive response enhances spatial exploration and produces more extended trajectories as $\gamma$ increases.
A much more dramatic change is observed as the Péclet number is decreased: the particle trajectory changes from the usual diffusive-like form to an almost-straight path with small random deviations.
As can be seen in Fig. \ref{fig:trajectory}, even relatively low coupling constant $\gamma=10$ leads to a quasi-straight motion at $P_e=0.01$.
Clearly, decreasing the Péclet number below 1 dramatically increases the persistence of the particle motion.
For some parameters, the particle maintains the direction of its motion over time intervals that are thousands of times greater than the intrinsic persistence time $D_\varphi^{-1}$ of the particle.
To better understand the observed behavior, we plot the orientation angle $\varphi$ and the preferred orientation angle $\varphi^*$ of the particle as a function of time for different values $\gamma$ and $P_e$ in Fig.\ref{fig:angle}.
Figure \ref{fig:angle} shows that while the amplitude of the fluctuations of the particle orientation about the preferred orientation remains comparable for the same values $\gamma$ regardless of $P_e$, the fluctuations of the preferred orientation decrease significantly as $P_e$ decreases.
Consequently, the orientation of the particle fluctuates about the preferred orientation, which remains almost fixed over a very long period of time, which explains the observed quasi-straight trajectories.
This effect is referred to as orientation locking in the following since the fluctuations of the particle orientation are locked in a relatively narrow range over long intervals of time.

\section{Analysis}
\label{sec:4}
\subsection{Linearized model}

\begin{figure}[!h]
    \centering
    \includegraphics[width=\linewidth]{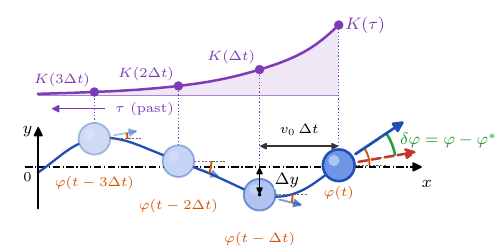}
    \caption{
        \label{fig:linearize} Schematic of the linearized model for $\gamma>0$. The particle moves at speed $v_0$ along $x$ with small transverse fluctuations $\Delta y$, covering $v_0\,\Delta t$ per time step. Past orientations $\varphi(t-k\Delta t)$ are weighted by the kernel $K(k\Delta t)$ (purple) and define the memory direction $\mathbf{P}^{*}=\mathbf{P}(\varphi^{*})$, with $\varphi^{*}(t)=\int_0^{\infty}K(\tau)\,\varphi(t-\tau)\,d\tau$ (red dashed arrow). The current direction $\mathbf{P}(\varphi)$ (blue arrow) deviates from it by $\delta\varphi=\varphi-\varphi^{*}$ (green arc). }
\end{figure}

In order to gain further insight into the nature of the anomalous persistence observed in the DNS results, we introduce an analytical model of orientational locking.
The model takes motion along a straight line at constant speed $v_0$ as the zero-order approximation and considers the leading order corrections due to small fluctuations of the orientation angle $\varphi$, which result in deviations of the particle path in the transverse direction (Figure~\ref{fig:linearize}).
This small-deviation approximation linearizes eq. \eqref{2} as
\begin{equation}
\label{linear_angle}
\dot{\varphi}(t) =\sqrt{2D_\varphi}\eta(t)+\epsilon\left[\varphi^{*}(t)-\varphi(t)\right].
\end{equation}
Here
\begin{equation}
    \label{eq:epsilon}
    \epsilon=-C_1^0\epsilon^0=\frac{\gamma D_\varphi}{8\pi}E_1(\lambda\tau_0),
\end{equation}
where $E_1$ is the exponential integral,
\begin{equation}
    \label{C1ref}
    C_1^0=\frac{S_0v_0}{8\pi D^2}E_1(\lambda\tau_0)
\end{equation}
is the value of $C_1$ computed in the zero-order approximation (motion along a straight line with velocity $v_0$) and
\begin{equation}
\lambda= \frac{V_0^2}{4D}=\frac{P^2_e D_\varphi}{4}
\label{lambda}
\end{equation}
is the rate of memory decay during a straight motion with velocity $v_0$.

In the leading-order approximation, the deviation of the preferred orientation from the $x$ direction is a linear combination of the past deviations of the particle orientation:
\begin{equation}
\label{linear_memory}
\varphi^*(t) = \int_0^{\infty} K(\tau)\,\varphi(t - \tau)\,d\tau,
\end{equation}
where $K$ is the linearized memory kernel.
The normalization condition 
\begin{equation}
    \label{Knorm}
    \int_0^{\infty} K(\tau)\,d\tau = 1
\end{equation}
follows from the consistency requirement that if $\varphi(t)=\varphi_0$ for all $t<0$, then $\varphi^*(0)=\varphi_0$.

Solving eqs. (\ref{linear_angle}) and (\ref{linear_memory}) together, an exact expression of the orientational fluctuations is obtained as a spectral integral
\begin{equation}
\langle\Delta\varphi(\tau)^2\rangle
=\frac{4D_\varphi}{\pi} \int_{0}^{\infty} \frac{ 1 - \cos\omega\tau}{\left|\,i\omega
  + \epsilon\!\left[1 - \hat{K}(\omega)\right]\right|^2} d\omega,
\label{eq:MSAD_derivation}
\end{equation}
where 
\begin{equation}
    \label{Komega}
    \hat{K}(\omega)=\int_0^\infty K(\tau)e^{-i\omega\tau}d\tau
\end{equation}
is the Fourier transform of $K$.

The large-$\tau$ limit of the integral (\ref{eq:MSAD_derivation}) can be deduced by rewriting it as
\begin{equation}
\langle\Delta\varphi(\tau)^2\rangle
=\frac{4D_\varphi\tau}{\pi} \int_{0}^{\infty} \frac{ 1 - \cos\zeta}{\zeta^2}\frac{d\zeta}{\left|i
  + \epsilon \hat{K}_1(\zeta/\tau)\right|^2},
\label{eq:MSADlimit}
\end{equation}
where $\zeta=\tau\omega$ and $\hat{K}_1(\omega)=[1-\hat{K}(\omega)]/\omega$.
As evident from comparing eqs. (\ref{Knorm}) and (\ref{Komega}), $\hat{K}(0)=1$.
Consequently, if $\hat{K}(\omega)$ is analytic at $\omega=0$, $\hat{K}_1(\zeta/\tau)$ at a fixed $\zeta$ tends to a finite limit as $\tau$ grows to infinity.
In this case, the integral tends to a constant for $\tau\rightarrow\infty$ so that the dynamics of $\varphi$ follows the classical diffusion law 
\begin{equation}
\label{MSR_regular}
\langle\Delta\varphi(\tau)^2\rangle=\frac{2D_\varphi}{\left|i+\epsilon \hat{K}_1(0)\right|^2}\tau.
\end{equation}

The situation changes if $\hat{K}_1(\omega)$ diverges at $\omega=0$.
Assuming $\hat{K}_1(\omega)\propto\omega^{-\nu}$ for $\omega\rightarrow 0$, where $1/2>\nu>0$ is an exponent, and neglecting the $i$ part of the denominator,
we obtain the following result:
\begin{equation}
\langle\Delta\varphi(\tau)^2\rangle
\propto\frac{4D_\varphi\tau}{\pi\epsilon^2} \int_{0}^{\infty} \frac{ 1 - \cos\zeta}{\zeta^2}\left(\frac{\zeta}{\tau}\right)^{2\nu}{d\zeta}\propto \tau^{1-2\nu}.
\label{eq:MSADsingular}
\end{equation}
Equation (\ref{eq:MSADsingular}) shows that if the memory kernel $\hat{K}$ is singular at $\omega=0$, the long-term angular dynamics becomes sub-diffusive, with the diffusion exponent decreasing to 0 in the $\nu\rightarrow 1/2$ limit.
For $\nu>1/2$, $\langle\Delta\varphi(\tau)^2\rangle$ saturates at a finite limit at $\tau\rightarrow\infty$, which corresponds to the orientation locking observed in DNS.

\subsection{Linearized memory kernel}

The exact expression of the memory kernel for the linearized problem is derived in Appendix \ref{app:kernel} and reads
\begin{multline}
    \label{eq:Komega_exact_full}
    \hat{K}(\omega)
    = \frac{1}{E_1(\lambda\tau_0)}
    \Bigg[
        \left(
             \frac{e^{-\lambda\tau_0}}{\tau_0}- \lambda\,E_1(\lambda\tau_0)
        \right)
        \frac{1-e^{-i\omega\tau_0}}{i\omega}
        \\
        \quad
    +\frac{i\omega+\lambda}{i\omega}\,E_1[(\lambda+i\omega)\tau_0]
    - \frac{\lambda\,e^{-i\omega\tau_0}}{i\omega}\,E_1(\lambda\tau_0)\Bigg].
\end{multline}
A straightforward expansion of eq. (\ref{eq:Komega_exact_full}) at $\omega=0$ yields
\begin{equation}
    \label{Komegaexp}
    \hat{K}(\omega)=1-i\frac{e^{-\lambda\tau_0}}{2\lambda E_1(\lambda\tau_0)}\omega+O(\omega^2)
\end{equation}
for given $\lambda>0$ (equivalently, $P_e>0$), which implies a finite value of $\hat{K}_1(0)$.
Consequently, the fluctuations of the orientation angle in the linearized model follow a classical linear growth for large enough $\tau$:
\begin{equation}
    \label{eq:MSR_long}
    \langle\Delta\varphi(\tau)^2\rangle=\frac{2D_\varphi\tau}{\left[1+\frac{\epsilon e^{-\lambda \tau_0}}{2\lambda E_1(\lambda\tau_0)} \right]^2} =2D_{eff}  \tau,
\end{equation}
where $D_{eff}$ is the effective orientational diffusion coefficient in linear approximation.

\begin{figure}
    \centering
    \includegraphics[width=\linewidth]{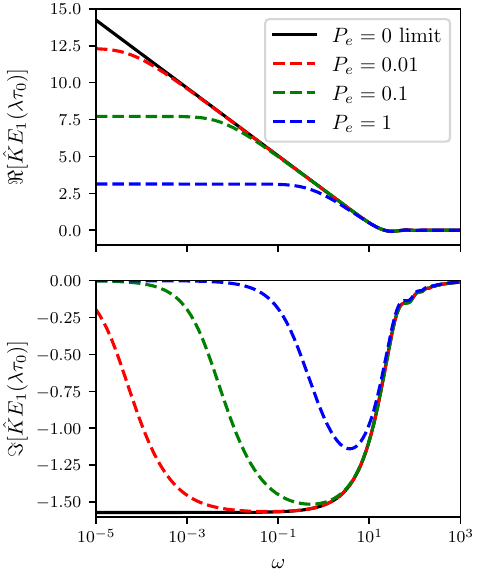}
    \caption{
        \label{fig:Komega}
        The singular limit $\lambda\rightarrow 0$ and the regularization for several values of $\lambda>0$ of $\hat{K} E_1(\lambda\tau_0)$ as a function of $\omega$. $\tau_0=0.1$.
    }
\end{figure}

\begin{figure}
    \centering
    \includegraphics[width=\linewidth]{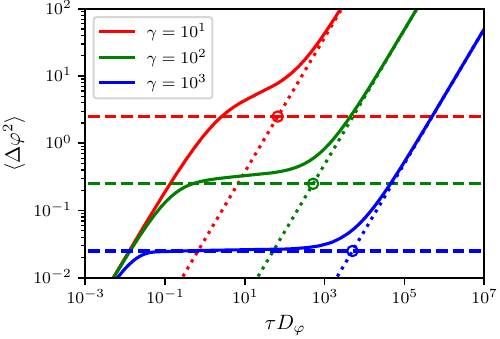}
    \caption{
        \label{fig:locking}
        Amplitude of the fluctuations of the orientation angle as a function of the time shift for several values of the effective coupling strength.
        Solid lines show the linearized model, eqs. (\ref{eq:MSAD_derivation}) and (\ref{eq:Komega_exact_full}).
        Slanted dotted lines mark the long-term diffusive regime, eq. (\ref{eq:MSR_long}).
        Horizontal dashed lines mark the fixed angle estimate obtained from the large-$\tau$ limit of eq. (\ref{eq:FA}).
        Symbols mark the transitions between these two regimes, characterized by the escape time $\tau_E$ given by eq. (\ref{eq:locking_time}). $Pe=0.2$, $\tau_0D_\varphi=0.1$.
    }
\end{figure}

The expansion (\ref{Komegaexp}) is valid only for $\omega<\lambda$ (as evidenced by $\lambda$ in the denominator of the term linear in $\omega$).
Beyond this limit, the dependence of $\hat{K}$ on $\omega$ follows a completely different trend, which can be appreciated from the following relation:
\begin{equation}
    \label{Komegasingular}
    \lim_{\lambda\rightarrow 0}\left[\hat{K}(\omega)E_1(\lambda\tau_0)\right]=i\frac{e^{-i\omega\tau_0}-1}{\omega\tau_0}+E_1(i\omega\tau_0),
\end{equation}
which is singular at $\omega=0$ due to the logarithmic singularity of $E_1$.
The product $\hat{K}(\omega)E_1(\lambda\tau_0)$ is plotted as a function of $\omega$ for several values of $\lambda$ in Fig. \ref{fig:Komega}.
As can be observed, finite $\lambda$ leads to regularization of the singular limit\cite{Farutin2024}:
The regularized functions follow the singular limit closely for large enough values of $\omega$, but deviate to a regular dependence for smaller values.
The point at which these deviations occur tends to 0 for $\lambda\rightarrow 0$.
This suggests that while the fluctuations $\varphi$ follow the classical diffusive behavior for large enough $\tau$, an orientational locking should be observed at smaller values of $\tau$ due to the quasi-singular behavior of the memory kernel.
This is indeed confirmed by plotting the amplitude of the orientational fluctuations in the linear approximation, as shown in Fig. \ref{fig:locking}.

As can be seen, the dependence of $\langle\Delta\varphi^2\rangle$ on $\tau$ in Fig. \ref{fig:locking} can be decomposed into 3 regimes:
The initial linear growth, an intermediate plateau, and the final linear growth, given by eq. (\ref{eq:MSR_long}).

The amplitude of the orientational fluctuations in the first two regimes is estimated by noting that the fluctuations of $\varphi^*$ are much smaller than the fluctuations of $\varphi$ for such $P_e$ and $\gamma$ that orientational locking is observed.
Consequently, $\varphi^*$ can be replaced by a constant.
This reduces the model to an Ornstein–Uhlenbeck process, for which the fluctuations are given by
\begin{equation}
    \label{eq:FA}
    \langle\Delta\varphi(\tau)^2\rangle    =
    \frac{2D_{\varphi}}{\epsilon}
    \left(
    1-e^{-\epsilon \tau}
    \right).
\end{equation}
This corresponds to a plateau value of $2D_{\varphi}/\epsilon$ and the characteristic time at which the transition from the initial orientational diffusion to the plateau occurs being equal to $\epsilon^{-1}$.
Equating the right hand side of eq. (\ref{eq:MSR_long}) with the plateau value of eq. (\ref{eq:FA}), the cross-over time-scale $\tau_E$ between these two regimes is estimated as 
\begin{equation}
    \label{eq:locking_time}
    \tau_E=\frac{\left[1+\frac{\epsilon e^{-\lambda\tau_0}}{2\lambda E_1(\lambda\tau_0)}\right]^2}{\epsilon}.
\end{equation}
This $\tau_E$ time corresponds to the time of escape of the orientation of the particle from the locked state: over time intervals larger than $\tau_E$, the trajectory no longer looks quasi-straight.
As can be seen in Fig. \ref{fig:locking}, eq. (\ref{eq:locking_time}) does indeed provide a good estimate for the upper boundary of the orientational locking regime.

\begin{figure*}[t]
    \begin{center}
        \includegraphics{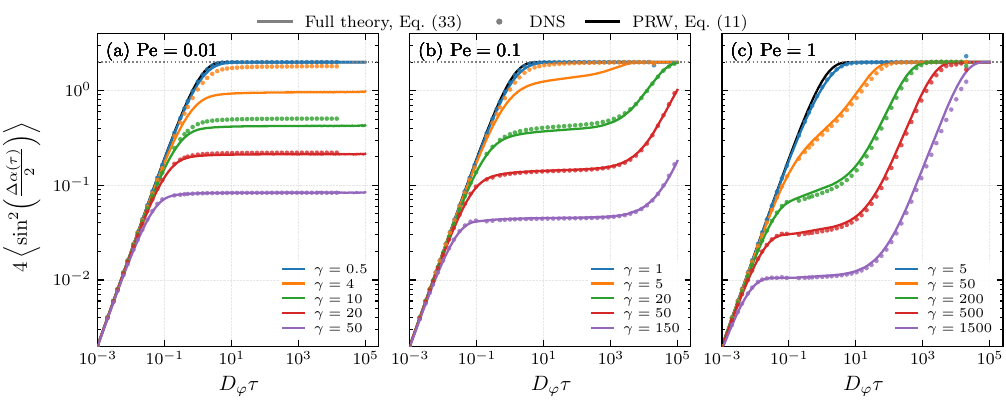}
     \caption{\label{fig:MSR} For a) $\mathrm{P_e}=0.01$ , b) $\mathrm{P_e}=0.1$ and c) $\mathrm{P_e}=1$, respectively, the 
mean square rotation (MSR) as a function
of the time shifts for several values of the effective coupling
strength $\gamma$.
The full-theory predictions (solid colored lines) (equation ~\ref{MSR_linear}, persistent random walk (PRW) where there is no coupling (equation ~\ref{eq:MSR_PRW})(solid black line), and the numerical results (dotted lines) are
shown together for comparison. The dotted horizontal line marks the saturation value $2$.}
\end{center}
\end{figure*}

\subsection{MSR}

The angular fluctuations given by eqs. (\ref{eq:MSAD_derivation}) and (\ref{eq:Komega_exact_full}) are compared to the DNS results in Fig. \ref{fig:MSR}.
The MSR is computed according to eq. (\ref{MSR}) for both the DNS and the analytical calculations.
The latter is possible because the fluctuations of $\Delta\varphi(\tau)$ in the linearized problem represent a linear combination of independent Gaussian noises and thus should also follow a Gaussian distribution.
Since $\langle\Delta\varphi(\tau)\rangle=0$, the probability density function of $\Delta\varphi(\tau)$ is fully known, which allows us to compute the MSR from the linearized model as
\begin{multline}
        4\left\langle\sin^2\frac{\Delta\varphi(\tau)}{2}\right\rangle=\\
        \frac{2}{\sqrt{2\pi\left\langle\Delta\varphi(\tau)^2\right\rangle}}\int_{-\infty}^\infty\left(1-\cos\varphi\right)\exp\left[-\frac{\varphi^2}{2\left\langle\Delta\varphi(\tau)^2\right\rangle}\right]d\varphi\\
        =2-2\exp\left(-\frac{\left\langle\Delta\varphi(\tau)^2\right\rangle}{2}\right).
    \label{MSR_linear}
\end{multline}
As can be seen in Fig. \ref{fig:MSR}, the linearized model quantitatively captures the dependence of the MSR on $\tau$ in a wide range of parameters.
Similarly to the linearized model, the dependence of the MSR on $\tau$ for large enough $\gamma$ can be decomposed into 3 stages: the initial diffusive growth, the intermediate plateau, and the long-time behavior.
Since the MSR measures the expectation of $4\sin^2(\Delta\varphi/2)$, it does not diverge at large $\tau$, saturating instead at $MSR=2$, which corresponds to the homogeneous distribution of $\Delta\varphi$.
In the intermediate regime, a quantitative agreement is observed for the plateau value for large enough $\gamma$ at all explored values of $P_e$.
Furthermore, the transition between the plateau and the long-time behavior shows a good agreement between the linearized model and DNS for $P_e=1$.
This suggests that the characteristic escape time $\tau_E$ in the linearized model, given by eq. (\ref{eq:locking_time}), remains applicable in the full problem.
Similarly, the decrease of the plateau value with increasing $\gamma$ and the widening of the plateau with decreasing $P_e$, obtained in the linearized model, are confirmed by the DNS.

\begin{figure*}
    \begin{center}
        \includegraphics{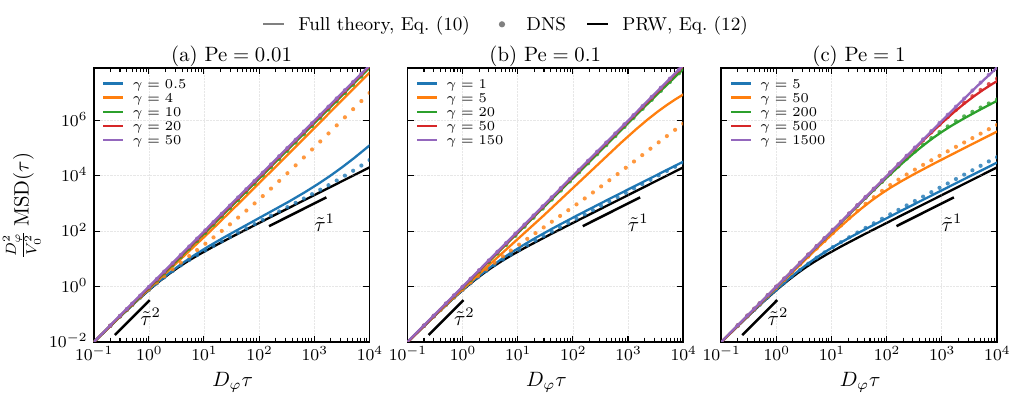}
     \caption{\label{fig:MSD} For a) $\mathrm{P_e}=0.01$ , b) $\mathrm{P_e}=0.1$ and c) $\mathrm{P_e}=1$, respectively, the 
mean square displacement (MSD) as a function
of the time shifts for several values of the effective coupling
strength $\gamma$. The full-theory predictions (solid colored lines), persistent random walk (PRW) where there is no coupling (solid black line), and the numerical results (dotted lines) are shown together for comparison.}
\end{center}
\end{figure*}

\subsection{MSD}

To quantify the effect of the orientational locking on the spatial dynamics, Fig.~\ref{fig:MSD} shows the mean square displacement, computed from Eq.~\eqref{MSD-MSR} for both the DNS and the analytical theory, for three values of Peclet number and several values of effective coupling strength $\gamma$. The PRW (Eq.~\eqref{eq:MSD_PRW}) is shown for comparison (black line). For
$D_\varphi\tau\lesssim1$, all curves collapse onto the PRW and display the
ballistic scaling $\mathrm{MSD}\propto\tau^2$. Beyond the bare persistence
time $1/D_\varphi$, however, the behaviors differ qualitatively: while the
PRW crosses over to normal diffusion, $\mathrm{MSD}\propto\tau$, the
autochemotactic particle remains ballistic over several decades. This directly reflects the anomalous persistence identified in the orientational dynamics: since the orientation remains locked around a spontaneously selected direction, the particle follows an almost straight trajectory over times much longer than
$1/D_\varphi$  with a reduced self-propulsion speed smaller than the intrinsic one $\mathrm{MSD}\simeq V_{\rm eff}^2\tau^2$ with 
\begin{equation}
    \label{vefff}
    V_{\rm eff}=v_0\,e^{-D_\varphi/(2\epsilon)}.
\end{equation}
The upper limit of the ballistic regime is thus pushed to the decorrelation time $\tau_E$, given by eq. (\ref{eq:locking_time}),
which increases rapidly with increasing $\gamma$ and decreasing $P_e$. It falls within the observation window only for the weakest coupling at $\mathrm{Pe}=1$ ($\gamma=50$ and $200$), where the breakdown of the ballistic regime is visible at $D_\varphi\tau\sim 2$. The analytical
predictions  quantitatively agree with the DNS for all parameters except
the weakest couplings at low P\'eclet number ($\gamma=0.5$ and $4$ at
$\mathrm{Pe}=0.01$, $\gamma=5$ at $\mathrm{Pe}=0.1$). In these cases,
the plateau of the angular MSD, $2D_\varphi/\epsilon$, is of order unity
[$\approx1.9$, $0.9$ and $1.2$, respectively], so that the orientational
fluctuations are no longer small and the linearization underlying the
theory breaks down. The DNS results then lie below the theoretical prediction,
indicating that the particle loses its direction faster than predicted by
the linear theory. 

\begin{figure}
    \centering
    \includegraphics{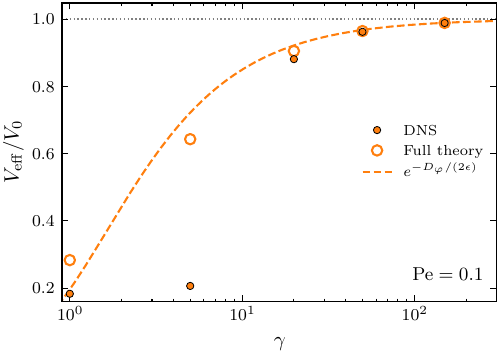}
    \caption{Effective velocity $V_{\rm eff}$ versus $\gamma$ at $\mathrm{Pe}=0.1$: DNS (filled symbols), full theory (open symbols), and
Eq. (\ref{vefff}) (dashed line)}
    \label{fig:veff}
\end{figure}

The reduction of the effective velocity can be quantified directly. Since the particle moves along an almost straight path, only the projection of its
self-propulsion onto the mean direction contributes to the net
displacement. To test this prediction, we extract $V_{\rm eff}$ from the
MSD as the median of $\sqrt{\mathrm{MSD}}/\tau$ over the locked regime,
$3/\epsilon\le\tau\le\min(\tau_E/2,\,T/10)$, where $T$ is the duration of
the simulation. The same estimator is applied to the DNS trajectories,
normalized by the measured mean speed $\langle|\mathbf v|\rangle$, and to
the MSD computed from the full linearized theory. Figure~\ref{fig:veff}
compares the results for $\mathrm{Pe}=0.1$. For
strong coupling, the orientational fluctuations are small and
$v_{\rm eff}\to v_0$: the particle moves essentially at its intrinsic speed
along a straight line. As $\gamma$ decreases, the plateau
$2D_\varphi/\epsilon$ grows and $v_{\rm eff}$ decreases, in agreement
between DNS, full theory, and Eq.~\eqref{vefff}. Deviations appear only
for the weakest coupling ($\gamma=5$), where the plateau reaches
$2D_\varphi/\epsilon\approx1.2$. In this regime the orientational fluctuations are no longer small, the linearization breaks down, and the DNS yield a lower effective velocity than predicted, in line with the deviations observed in the MSD.

The linearized model predicts classical diffusion of the particle orientation in the large-$\tau$ limit.
This should lead to a normal spatial diffusion of the particle.
However, this contradicts the assumption of the quasi-ballistic motion of the particle, which was used to derive the linearized memory kernel in eq. (\ref{eq:Komega_exact_full}).
As a consequence, the DNS results correspond to an anomalous spatial diffusion of the particle with diffusion coefficient scaling as $\sim\ln\tau$ in the large-$\tau$ limit, as was also found in \cite{Romano2026}.

\subsection{Phase diagram }

\begin{figure*}[t]
    \begin{center}
        \includegraphics{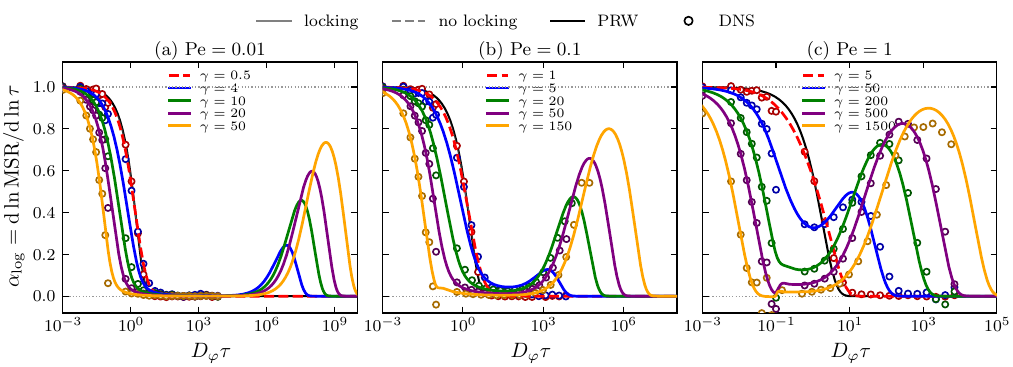}
     \caption{\label{fig:alpha} Local logarithmic slope of the MSR, $\alpha_{\log} =\mathrm{d}\ln\mathrm{MSR}/\mathrm{d}\ln\tau$, for (a) $\mathrm{Pe}=0.01$, (b) $\mathrm{Pe}=0.1$, and
(c) $\mathrm{Pe}=1$ . Where the full-theory predictions (solid colored lines), persistent random walk (PRW) (solid black line), and the numerical results (circle) are shown together for comparison. Solid (dashed) lines denote parameters with (without) orientational locking, identified by a rebound $\Delta\alpha_{\log}>10^{-3}$ after the minimum.}
\end{center}
\end{figure*}

\begin{figure}[!h]
    \centering
    \includegraphics{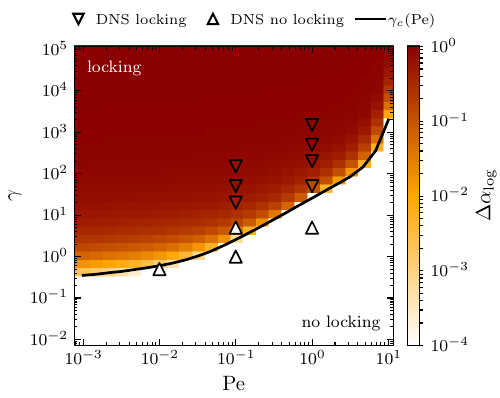}
    \caption{
        \label{fig:phase2}Locking phase diagram in the $(\mathrm{Pe},\gamma)$ plane. Color: rebound amplitude $\Delta\alpha_{\log}$ of the local slope of the MSR, computed from the full theory. The black line, $\Delta\alpha_{\log}=10^{-3}$, separates the locking regime (top) from the no-locking regime (bottom). Symbols indicate the parameters of the DNS.}
\end{figure}

To characterize the emergence of anomalous orientational persistence and distinguish it from the conventional relaxation of a persistent random walk, we examine the local logarithmic slope of the mean-squared reorientation (MSR), $\alpha_{\log}(\tau)=\mathrm{d}\ln\mathrm{MSR}/\mathrm{d}\ln\tau$, shown in
Fig.~\ref{fig:alpha}. For the PRW, $\alpha_{\log}$ decreases monotonically from $1$ (free rotational diffusion) to $0$ (saturation of the MSR at $2$), and a weak coupling ( $\gamma \le 10$ at $\mathrm{Pe}=1$) leaves this behavior essentially unchanged. In contrast, sufficiently strong coupling produces a distinctive non-monotonic evolution of \(\alpha_{\log}\), revealing three successive dynamical regimes.  It first drops to nearly zero on a time scale of order $1/\epsilon$, as the MSR reaches its plateau $2[1-e^{-D_\varphi/\epsilon}]$ and the orientation becomes confined around a spontaneously selected direction. It then remains close to zero over up to several decades, which is the signature of the locked state. Finally, it rises again, passes through a maximum, and decays back to zero, exhibiting a pronounced rebound that signals the progressive loss of orientational memory and the onset of effective rotational diffusion. This rebound marks the escape from the locked state at $\tau\sim\tau_E$, after which the fluctuations of the orientation start to increase again until reaching saturation at $MSR=2$. 

In Figure~\ref{fig:alpha}, we can see clearly that as the effective coupling strength $\gamma$ increases, the intermediate plateau becomes more pronounced and the rebound shifts toward longer times, reflecting the growing stability of the locked orientation. The rebound amplitude
$\Delta\alpha_{\log}=\alpha_{\max}-\alpha_{\min}$ thus provides a
quantitative criterion for locking. Figure~\ref{fig:phase2} maps
$\Delta\alpha_{\log}$ over the $(\mathrm{Pe},\gamma)$ plane, showing the resulting partition for the threshold $\Delta\alpha_{\log}=10^{-3}$. Locking occurs above a critical coupling $\gamma_c(\mathrm{Pe})$, which levels off at a value of order unity at low P\'eclet number and increases approximately linearly with $\mathrm{Pe}$ for $\mathrm{Pe}\gtrsim0.1$, corresponding to an almost constant critical bare coupling $\epsilon_0$ since $\gamma\propto\epsilon_0\,\mathrm{Pe}$.
This trend reflects the competition between self-propulsion and chemical memory: as the particle moves faster, it separates more rapidly from the chemical field generated along its previous trajectory, requiring stronger chemotactic interactions to maintain orientational confinement.

\section{Effect of additional parameters}
\label{sec:5}
\subsection{Finite chemical degradation ($\beta \neq 0$)}
\label{subsection:beta}

\begin{figure*}
    \begin{center}
        \includegraphics{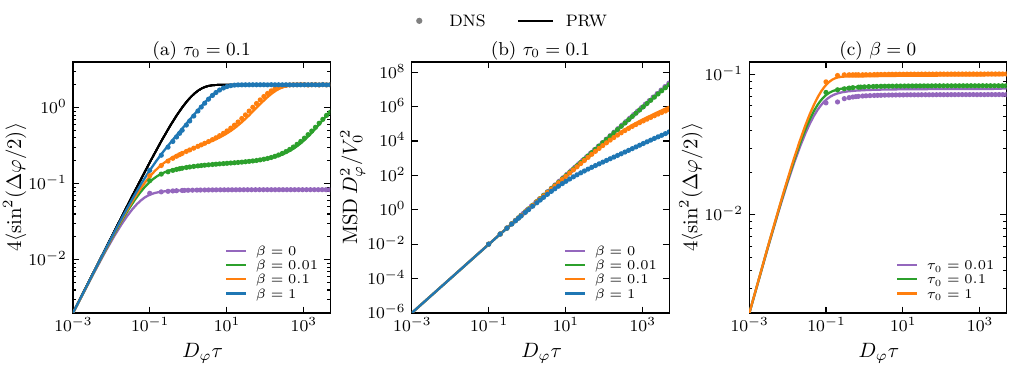}
     \caption{\label{fig:betaandtau0} Effect of the decay rate $\beta$ and of the cutoff time $\tau_0$, from the full theory at $\mathrm{Pe}=0.01$ and $\gamma=50$. (a) MSR and (b) dimensionless MSD for $\beta=0$, $0.01$, $0.1$, and $1$ at $\tau_0=0.1$. (c) MSR for $\tau_0=0.01$, $0.1$, and $1$ at $\beta=0$; black lines: PRW.}
\end{center}
\end{figure*}
The results above are obtained for a non-degrading chemical field ($\beta = 0$), for which the memory is limited only by diffusion and by the spatial separation between the current and past particle positions. In this section, we investigate the effect of chemical degradation on the dynamics of the particle. Introducing a finite decay rate $\beta > 0$ (Fig.~\ref{fig:betaandtau0}.a and b) is manifested as an independent exponential decay  in the Green's kernel (equation ~(\ref{Green2})). This factor progressively suppresses the contribution of older parts of the trajectory to the current chemotactic reorientation. This effect introduces an additional multiplier $e^{-\beta \tau}$ into the linearized memory kernel $K(\tau)$, which can be adsorbed by redefining $\lambda$ as $\lambda=V_0^2/(4D)+\beta$ for $\beta>0$. As a result, chemical degradation reduces the effective memory time of the system.

Increasing $\beta$ is therefore expected to weaken the memory-induced orientational locking. For small degradation rates, the behavior remains close to the $\beta=0$ case, with an MSR plateau and persistent motion when the coupling is strong. However, for larger $\beta$, the memory kernel decays more rapidly, the particle becomes less sensitive to its distant past trajectory, and the orientation locking regime is weakened or eventually lost. In this limit, the dynamics recovers the usual ballistic to diffusive crossover of an active Brownian particle. As evident from Fig.~\ref{fig:betaandtau0}~(a), the linearized model successfully reproduces the DNS results at all explored values of $\beta$.

Thus, comparing $\beta =0$ and $\beta \neq 0$ allows us to separate the role of long-lived chemical memory from that of short-lived chemical feedback. This comparison is essential to determine whether anomalous transport is controlled by persistent chemical traces or whether it can survive when the chemical field has a finite degradation time.

\subsection{Effect of the cutoff time $\tau_0$}
\label{subsection:tau0}

In the simulations presented above, the memory time $\tau_0$ is fixed at $\tau_0 = 0.1$. Equations (\ref{linear_angle}) and (\ref{eq:epsilon}) suggest that the value of $\tau_0$ enters the effective chemotactic strength $\epsilon$ as a combination $\lambda\tau_0$ in $E_1$.
Decreasing $\tau_0$ from 0.1 to 0.01 (Fig.~\ref{fig:betaandtau0}.c) pushes therefore $\lambda \tau_0$ toward the logarithmically divergent regime of $E_1$, increasing $\epsilon$ and, through the plateau value $2D_{\varphi}/\varepsilon$, reducing the amplitude of the MSR plateau. In contrast, increasing $\tau_0$ to 1 reduces the short-time chemotactic feedback and can weaken the effective alignment induced by the self-generated field. Consequently, the MSR plateau may become higher or less pronounced, indicating weaker orientation locking.

\section{Conclusion and discussion}
\label{section:conclusion}

In this work, we investigated the dynamics of a single autochemotactic particle moving in an unbounded two-dimensional medium. The particle continuously secretes a chemical substance and reorients in response to the gradient of its self-generated concentration field. Since this field diffuses and persists over time, it stores information about the past trajectory and introduces memory into the angular dynamics.

Our results show that this chemical memory can strongly modify the long- and intermediate-term transport of the particle.
The short-term behavior is ballistic motion with velocity given by the intrinsic velocity of the particle, as is expected of a standard persistent active particle.
The long-term behavior is weakly super-diffusive, with diffusion coefficient scaling as the logarithm of time, as already observed for a simpler model of an autochemotactic brownian particle\cite{Romano2026}.
However, for small Péclet number and strong positive coupling, the self-generated chemical feedback induces a qualitatively different intermediate regime.
In this regime, the fluctuations of the orientation of the particle remain confined in a more-or-less narrow range over time intervals that are much longer than the intrinsic time scale of the orientational diffusion of the particle.
This effect occurs because the preferred orientation of the particle becomes locked along a random direction predefined by the history of the motion of the particle, reducing the short- and intermediate-term orientational dynamics of the particle to an Ornstein-Uhlenbeck process.
This results in nearly straight, persistent trajectories.
Importantly, this persistent motion is not simply an ordinary ballistic motion at the intrinsic speed $v_0$:
The particle moves with an effective velocity smaller than $v_0$ as a consequence of the small transverse deviations due to the fluctuations in the particle orientation.

These results demonstrate that autochemotactic memory provides a physical route to anomalous transport in active particles. Depending on the Péclet number and the coupling strength, the system can display diffusive, superdiffusive, or orientation-locked regimes. The analysis of the orientational mean-square displacement is therefore essential for understanding the mechanism behind the observed transport behavior.

Finally, the effects of finite chemical degradation $ \beta \neq 0$ and of the cutoff time $\tau_0$ remain important directions for further analysis. Chemical degradation is expected to reduce the lifetime of the memory field, while the cutoff time controls the short-time contribution of the memory kernel. Studying these effects will clarify the robustness of memory-induced orientation locking and help determine the conditions under which anomalous transport persists.

A previous study with the same model has shown that positive autochemotaxis enhances the long-term diffusion coefficient of the particle, provided that chemical degradation rate is greater than 0.
The present work goes further by establishing that this enhancement of diffusion occurs because the particle moves ballistically over long intervals of time.

The explicit expression of the linearized memory kernel for the auto-chemotactic motion, derived here, can be applied to other related problems.
In particular, it would be interesting to apply this approach to the long-term super-diffusive dynamics of the particle, for which the scaling coefficient is not known even in the simpler model of an autochemotactic Brownian particle\cite{Romano2026}.

As shown here, autochemotaxis not only enhances space exploration but also allows the moving agent to maintain the direction of its motion over prolonged intervals of time.
This memory-induced enhancement of ballistic transport can have biological functions or be exploited in the design of artificial motile particles.
As a consequence, it is important to clarify how this mechanism acts in the presence of more or less complex geometrical obstacles.
Similarly, the effects of the advection of the chemical by fluid flow created by the moving particle can be another topic for future research.

\begin{acknowledgments}
We acknowledge financial support from CNES (Center National d’Etudes Spatiales),  the French-German University Program ``Living Fluids'' (Grant No.~CFDA-Q1-14) and from the National Center for Scientific and Technical Research (CNRST, Morocco) through a two-year doctoral excellence scholarship. We thank P. Beys and V. Duffour for their IT support. The simulations were carried out on the Cactus2 cluster of the CIMENT infrastructure, which is supported by the Rh\^one-Alpes region (Grant No.~CPER07\_13\_CIRA).
\end{acknowledgments}

\appendix
\section{Numerical integration of the chemical memory and orientation dynamics}
\label{appendix::method}

\subsection{Stochastic local linearization of the orientation}
\label{appendix::orientation}

The main challenge in solving the orientational dynamics equation is its stiffness for $\gamma\gg 1$, which limits the maximum time step if solved explicitly with Euler–Maruyama or similar methods.
Interestingly, the orientational dynamics becomes simplified in the $\gamma\gg 1$ limit, since the amplitude of orientational fluctuations during a single time step decreases as $\gamma$ increases for a fixed time step.
Here we take advantage of this simplification by integrating the orientation dynamics using a stochastic local linearization scheme. 

At each time step $t_n$, the chemical gradient is held fixed, and the angular drift is linearized around the current orientation $\varphi_n\equiv\varphi(t_n)$.

The angular drift is given by

\begin{equation}
f(\varphi) = \epsilon_0 C_1(t_n) \sin[\varphi^*(t_n)-\varphi].
\end{equation}

Expanding this expression to first order around $\varphi_n$ gives

\begin{equation}
f(\varphi) \simeq f_n+J_n(\varphi-\varphi_n),
\label{eq:drift_linearization}
\end{equation}

where

\begin{equation}
f_n= \epsilon_0 C_1(t_n) \sin[\varphi^*(t_n)-\varphi_n],
\label{eq:fn_appendix}
\end{equation}

and

\begin{equation}
J_n= -\epsilon_0 C_1(t_n) \cos[\varphi^*(t_n)-\varphi_n].
\label{eq:Jn_appendix}
\end{equation}

Introducing the angular deviation $\delta\varphi(s)=\varphi(t_n+s)-\varphi_n$, the locally linearized stochastic equation becomes

\begin{equation}
d\delta\varphi= (f_n+J_n\delta\varphi)\,ds+\sqrt{2D_\varphi}\,dW_s,\qquad \delta\varphi(0)=0.
\label{eq:linear_phi_appendix}
\end{equation}
where $dW_s$ represents the unit Gaussian white noise.

This linear stochastic equation can be integrated exactly over the time step $\Delta t$, yielding
\begin{equation}
\varphi_{n+1}=\varphi_n+f_n\frac{e^{J_n\Delta t}-1}{J_n}+\eta_\varphi,
\label{eq:phi_update_appendix}
\end{equation}
where $\eta_\varphi$ is a zero-mean Gaussian variable with variance

\begin{equation}
\left\langle\eta_\varphi^2\right\rangle =
\frac{D_\varphi}{J_n} \left(e^{2J_n\Delta t}-1\right).
\label{eq:phi_variance_appendix}
\end{equation}

To update the particle position, we also calculate the integrated angular deviation over the time step,

\begin{equation}
U_n=\int_0^{\Delta t}\delta\varphi(s)\,ds.
\end{equation}

Integrating the linearized equation gives

\begin{equation}
U_n= f_n\frac{e^{J_n\Delta t}-1-J_n\Delta t}{J_n^2}+\eta_U,
\label{eq:U_appendix}
\end{equation}

where $\eta_U$ is a zero-mean Gaussian variable with variance

\begin{equation}
\begin{aligned}
\left\langle\eta_U^2\right\rangle =\frac{2D_\varphi}{J_n^2}
\bigg[&\frac{e^{2J_n\Delta t}-1}{2J_n}\\
&-2\frac{e^{J_n\Delta t}-1}{J_n}+\Delta t\bigg].
\end{aligned}
\label{eq:U_variance_appendix}
\end{equation}

The covariance between the two stochastic increments is

\begin{equation}
\left\langle\eta_\varphi\eta_U\right\rangle=D_\varphi\frac{(e^{J_n\Delta t}-1)^2}{J_n^2}.
\label{eq:cov_appendix}
\end{equation}

The increments $\eta_\varphi$ and $\eta_U$ are generated as correlated Gaussian variables using the covariance matrix

\begin{equation}
\boldsymbol{\Sigma}_n=\begin{pmatrix}
\left\langle\eta_\varphi^2\right\rangle &
\left\langle\eta_\varphi\eta_U\right\rangle\\
\left\langle\eta_\varphi\eta_U\right\rangle &
\left\langle\eta_U^2\right\rangle
\end{pmatrix}.
\label{eq:cov_matrix_appendix}
\end{equation}

The average orientation over the time step is then obtained as

\begin{equation}
\overline{\varphi}_n=\varphi_n+\frac{U_n}{\Delta t}.
\label{eq:average_phi_appendix}
\end{equation}

Finally, the particle position is updated according to

\begin{equation}
\mathbf r_0(t_{n+1})=\mathbf r_0(t_n)+V_0\Delta t
\begin{pmatrix}
\cos\overline{\varphi}_n\\
\sin\overline{\varphi}_n
\end{pmatrix}.
\label{eq:position_update_appendix}
\end{equation}

For $J_n\rightarrow0$, the expressions are evaluated using their regular limits to avoid numerical cancellation.

\subsection{Evaluation of the chemical memory}
\label{appendix::Green}
The integration in eq. (\ref{Green2}) is the most-time consuming part of the DNS.
Unlike the case of $\beta>0$, for which the Green's kernel decays exponentially with time for a fixed $\Delta r$, the decay is only algebraic for $\beta=0$.
As a consequence, there is no {\it a priori} upper cut-off time in eq. (\ref{Green2}) beyond which the contributions of the past  trajectory of the particle can be neglected.
This means that first, the entire trajectory of the particle must be taken into account when integrating eq. (\ref{Green2}) and second, an initial transient dynamics can occur at the start of the simulation before a sufficiently long known trajectory is accumulated.
The second difficulty comes from the divergence of the Green's function in eq. (\ref{Green2}) in the limit $\tau\rightarrow 0$.
Even if we use a finite cut-off time $\tau_0$ in eq. (\ref{Green2}), this divergence means that time steps must be much smaller than $\tau_0$ in order to evaluate this integral with a good precision.

To address these challenges, the integral (\ref{Green2}) is divided into three contributions: 
\begin{equation}
\mathbf{\nabla}c_{\tau_0}=\mathbf{\nabla}c_{\mathrm{past}}+\mathbf{\nabla}c_{\mathrm{far}}+\mathbf{\nabla}c_{\mathrm{near}},
\label{eq:gradient_split}
\end{equation}
where the prehistory $\mathbf{\nabla}c_{\mathrm{past}}$ corresponds to $\tau>t$, the far history $\mathbf{\nabla}c_{\mathrm{far}}$ corresponds to $t\ge\tau>\tau_c$, the near history $\mathbf{\nabla}c_{\mathrm{near}}$ corresponds to $\tau_c\ge\tau\ge\tau_0$ and the separation time $\tau_c$ is chosen as $100D_\varphi^{-1}$.
Each contribution is calculated using a numerical treatment appropriate to its time range.

The prehistory corresponds to the particle trajectory before the beginning of the simulation, $t'<0$.
Since these positions are not available from the numerical trajectory, we assume that the particle moved along a straight line with constant velocity
$V_0$ and initial orientation $\varphi_0=0$:
\begin{equation}
 r_0(t')= r_0(0)+V_0t'\hat{ e}_0,\quad \quad \hat{ e}_0=(cos\varphi_0,sin\varphi_0).
\end{equation}
The displacement between the current particle position and a point on the prehistory trajectory becomes therefore a linear function of $\tau=t-t'$:
\begin{equation}
 \mathbf{\Delta} r_{past}(\tau) =r_0(t)- r_0(0)+V_0(\tau-t)\hat{ e}_0.
\end{equation}
The prehistory contribution is consequently readily evaluated by any conventional quadrature scheme for improper integrals.

The far-history contribution corresponds to the earlier part of the simulated trajectory, beyond the separation time $(\tau_c)$.
\begin{equation}
\mathbf{\nabla}c_{\mathrm{far}}
=
-\frac{S_0}{8\pi D^2}
\int_{\min(t,\tau_c)}^{t}
\frac{\mathbf{\Delta} r(\tau)}{\tau^2}
\exp\left[-\frac{|\mathbf{\Delta} r(\tau)|^2}{4D\tau}\right]
\,d\tau,
\label{eq:gradient_far}
\end{equation}
for $t>\tau_c$, and vanishes otherwise. It is calculated from the stored particle positions using trapezoidal integration.

The near-history contribution corresponds to the most recent part of the particle trajectory:
\begin{equation}
\mathbf{\nabla}c_{\mathrm{near}}
=
-\frac{S_0}{8\pi D^2}
\int_{\tau_0}^{\min(t,\tau_c)}
\frac{ \mathbf{\Delta} r(\tau)}{\tau^2}
\exp\left[-\frac{|\mathbf{\Delta} r(\tau)|^2}{4D\tau}\right]
\,d\tau.
\label{eq:gradient_near}
\end{equation}
This contribution requires particular attention because the chemical memory kernel is strongly dependent on the time lag at short times.
Using only the simulation time step $(\Delta t)$ to evaluate this integral may introduce significant discretization errors.
To improve the integration accuracy without reducing the time step of the entire simulation, we use a finer integration step $\Delta t_{\mathrm{int}}=0.001D_\varphi^{-1}$ to evaluate (\ref{eq:gradient_near}) with intermediate points obtained by linear interpolation.

\section{Derivation of the linearized memory kernel}
\label{app:kernel}

We linearize the motion around a straight trajectory along $\mathbf e_x$,
assuming small heading angles, $|\varphi|\ll1$. With
$\mathbf P=(\cos\varphi,\sin\varphi)$, the velocity is, to the first order in
$\varphi$, $\dot{\mathbf r}\simeq v_0\,\mathbf e_x+v_0\varphi(t)\,\mathbf e_y$.
The separation $\Delta\mathbf r$ between the current position and a past position is therefore
\begin{equation}
\Delta\mathbf r\equiv \mathbf r(t)-\mathbf r(t-\tau)\simeq v_0\tau\,\mathbf e_x+v_0\,\Phi(t,\tau)\,\mathbf e_y.
\label{eq:A_sep} 
\end{equation}
where
\begin{equation}
  \Phi(t,\tau)=\int_{t-\tau}^{t}\varphi(t'')\,dt'' . 
\end{equation}
Since the transverse contribution to $\Delta r^2$ is of order $\varphi^2$, the
modulus and polar angle $\alpha$ of this vector are, to the first order,
\begin{equation}
|\Delta\mathbf r|\simeq v_0\tau,\qquad
\alpha\simeq \frac{1}{\tau}\,\Phi(t,\tau).
\label{eq:A_alpha}
\end{equation}
Inserting Eq.~\eqref{eq:A_alpha} into Eq.~\eqref{Green2} gives
\begin{multline}
\nabla c_{\tau_0}[\mathbf r_0(t),t]\simeq-\frac{S_0v_0}{8\pi D^2}
\int_{\tau_0}^{\infty}\frac{e^{-\lambda\tau}}{\tau}
\left[\mathbf e_x+\frac{\Phi(t,\tau)}{\tau}\,\mathbf e_y\right]d\tau\\
=-\frac{S_0v_0}{8\pi D^2}\left[\mathbf e_xE_1(\lambda\tau_0)+\mathbf e_y\int_{\tau_0}^\infty\frac{e^{-\lambda\tau}}{\tau^2}\Phi(t,\tau)\right],
\label{eq:A_grad}
\end{multline}
where
$E_1(z)=\int_z^\infty e^{-u}u^{-1}du$ is the exponential integral.

The transverse component of $\nabla c_{\tau_0}$ carries the memory of the past orientations in the linear approximation.
Comparing eq. (\ref{eq:A_grad}) with eq. (\ref{regularized_gradient}) shows that $C_1(t)=C_1^0$ (used in eqs. (\ref{linear_angle}) and (\ref{C1ref})) and provides us with the following expression for the preferred orientation angle:
\begin{equation}
    \label{phistar}
    \varphi^*(t)=\frac{1}{E_1(\lambda\tau_0)}\int_{\tau_0}^{\infty}\frac{e^{-\lambda\tau}}{\tau^2}\,\Phi(t,\tau)\,d\tau.
\end{equation}

 Writing $\Phi(t,\tau)=\int_0^{\tau}\varphi(t-s)\,ds$ and exchanging the order
of integration, the domain $\{\tau\geq\tau_0,\,0\leq s\leq\tau\}$ becomes
$\{s\geq0,\,\tau\geq\max(s,\tau_0)\}$, and

\begin{equation}
\int_{\tau_0}^{\infty}\frac{e^{-\lambda\tau}}{\tau^2}\,\Phi(t,\tau)\,d\tau
=\int_0^{\infty}\varphi(t-s)\,I(s)\,ds,
\label{eq:A_lin}
\end{equation}

\begin{equation}
I(s)=\int_m^{\infty}\frac{e^{-\lambda\tau}}{\tau^2}\,d\tau=e^{-\lambda m}/m-\lambda E_1(\lambda m),
\end{equation}
where $m=\max(s,\tau_0)$.
Equation~\eqref{eq:A_lin} thus takes exactly the form of the linearized model, Eq.~\eqref{linear_memory}, with
\begin{equation}
K(\tau)=\frac{1}{E_1(\lambda\tau_0)}
\left[\frac{e^{-\lambda\max(\tau,\tau_0)}}{\max(\tau,\tau_0)}
-\lambda E_1\big(\lambda\max(\tau,\tau_0)\big)\right].
\label{eq:A_K}
\end{equation}
Exchanging the integrals back shows that
$\int_0^\infty I(s)\,ds=\int_{\tau_0}^\infty e^{-\lambda\tau}\tau^{-1}d\tau
=E_1(\lambda\tau_0)$, so the kernel is normalized,
$\int_0^\infty K(\tau)\,d\tau=1$, as required by Eq.~\eqref{Knorm}.
The kernel is constant for $\tau<\tau_0$ and decays as
$K(\tau)\simeq e^{-\lambda\tau}/[\lambda\tau^2E_1(\lambda\tau_0)]$ for $\lambda\tau\gg1$.

\subsection{Fourier transform of the kernel}
The integral $\int_0^\infty K(\tau)\,e^{-i\omega\tau}d\tau$  in eq. (\ref{Komega}) is split at $\tau=\tau_0$.
Integrating the part $\tau<\tau_0$ is trivial since $K(\tau)$ is constant on this interval.
The part $\tau>\tau_0$ is evaluated using
\begin{equation}
\int_{\tau_0}^\infty e^{-(\lambda+i\omega)\tau}\tau^{-1}d\tau
=E_1[(\lambda+i\omega)\tau_0],
\end{equation}
while
$\int_{\tau_0}^\infty E_1(\lambda\tau)e^{-i\omega\tau}d\tau$ is integrated by parts to obtain
\begin{multline}
    \label{eq:Komega}
    E_1(\lambda\tau_0)\,\hat K(\omega)
    =  \left(
             \frac{e^{-\lambda\tau_0}}{\tau_0}- \lambda\,E_1(\lambda\tau_0)
        \right)
        \frac{1-e^{-i\omega\tau_0}}{i\omega}
        \\
        \quad
    +\frac{i\omega+\lambda}{i\omega}\,E_1[(\lambda+i\omega)\tau_0]
    - \frac{\lambda\,e^{-i\omega\tau_0}}{i\omega}\,E_1(\lambda\tau_0),
\end{multline}
whence eq. (\ref{eq:Komega_exact_full}) follows trivially.

\bibliographystyle{unsrt}
\bibliography{reference}

@book{Berg2004,
  author    = {Berg, Howard C.},
  title     = {E. coli in Motion},
  publisher = {Springer},
  address   = {New York},
  year      = {2004},
  doi       = {10.1007/b97370}
}

@article{Vicsek2012,
  author  = {Vicsek, Tam{\'a}s and Zafeiris, Anna},
  title   = {Collective Motion},
  journal = {Physics Reports},
  volume  = {517},
  number  = {3--4},
  pages   = {71--140},
  year    = {2012},
  doi     = {10.1016/j.physrep.2012.03.004}
}

@article{Paxton2004,
  author  = {Paxton, Walter F. and Kistler, Kevin C. and Olmeda, Christine C.
             and Sen, Ayusman and St. Angelo, Sarah K. and Cao, Yanyan
             and Mallouk, Thomas E. and Lammert, Paul E. and Crespi, Vincent H.},
  title   = {Catalytic Nanomotors: Autonomous Movement of Striped Nanorods},
  journal = {Journal of the American Chemical Society},
  volume  = {126},
  number  = {41},
  pages   = {13424--13431},
  year    = {2004},
  doi     = {10.1021/ja047697z}
}

@article{Elgeti2015,
  author  = {Elgeti, Jens and Winkler, Roland G. and Gompper, Gerhard},
  title   = {Physics of Microswimmers---Single Particle Motion and
             Collective Behavior: A Review},
  journal = {Reports on Progress in Physics},
  volume  = {78},
  number  = {5},
  pages   = {056601},
  year    = {2015},
  doi     = {10.1088/0034-4885/78/5/056601}
}

@article{Bechinger2016,
  author  = {Bechinger, Clemens and Di Leonardo, Roberto and L{\"o}wen, Hartmut
             and Reichhardt, Charles and Volpe, Giorgio and Volpe, Giovanni},
  title   = {Active Particles in Complex and Crowded Environments},
  journal = {Reviews of Modern Physics},
  volume  = {88},
  number  = {4},
  pages   = {045006},
  year    = {2016},
  doi     = {10.1103/RevModPhys.88.045006}
}

@article{Shaebani2020,
  author  = {Shaebani, M. Reza and Wysocki, Adam and Winkler, Roland G.
             and Gompper, Gerhard and Rieger, Heiko},
  title   = {Computational Models for Active Matter},
  journal = {Nature Reviews Physics},
  volume  = {2},
  pages   = {181--199},
  year    = {2020},
  doi     = {10.1038/s42254-020-0152-1}
}

@book{Bray2001,
  author    = {Bray, Dennis},
  title     = {Cell Movements: From Molecules to Motility},
  edition   = {2},
  publisher = {Garland Publishing},
  address   = {New York},
  year      = {2001}
}

@article{Liebchen2018,
  author  = {Liebchen, Benno and L{\"o}wen, Hartmut},
  title   = {Synthetic Chemotaxis and Collective Behavior in Active Matter},
  journal = {Accounts of Chemical Research},
  volume  = {51},
  number  = {12},
  pages   = {2982--2990},
  year    = {2018},
  doi     = {10.1021/acs.accounts.8b00215}
}

@article{Kranz2016,
  author  = {Kranz, W. Till and Gelimson, Anatolij and Zhao, Kun
             and Wong, Gerard C. L. and Golestanian, Ramin},
  title   = {Effective Dynamics of Microorganisms That Interact
             with Their Own Trail},
  journal = {Physical Review Letters},
  volume  = {117},
  number  = {3},
  pages   = {038101},
  year    = {2016},
  doi     = {10.1103/PhysRevLett.117.038101}
}

@article{Berg1972,
  author  = {Berg, Howard C. and Brown, Douglas A.},
  title   = {Chemotaxis in {Escherichia coli} Analysed by
             Three-Dimensional Tracking},
  journal = {Nature},
  volume  = {239},
  number  = {5374},
  pages   = {500--504},
  year    = {1972},
  doi     = {10.1038/239500a0}
}

@article{Anchutkin2024,
  author  = {Anchutkin, Gleb and Cichos, Frank and Holubec, Viktor},
  title   = {Run-and-Tumble Motion of Ellipsoidal Microswimmers},
  journal = {Physical Review Research},
  volume  = {6},
  number  = {4},
  pages   = {043101},
  year    = {2024},
  doi     = {10.1103/PhysRevResearch.6.043101}
}

@article{Moldenhawer2022,
  author  = {Moldenhawer, Tanja and Moreno, Eduardo and Schindler, Daniel
             and Flemming, Stefan and Holschneider, Matthias
             and Huisinga, Wilhelm and Alonso, Sergio and Beta, Carsten},
  title   = {Spontaneous Transitions between Amoeboid and Keratocyte-Like
             Modes of Migration},
  journal = {Frontiers in Cell and Developmental Biology},
  volume  = {10},
  pages   = {898351},
  year    = {2022},
  doi     = {10.3389/fcell.2022.898351}
}

@article{Zaferani2023,
  author  = {Zaferani, Mehdi and Abbaspourrad, Alireza},
  title   = {Biphasic Chemokinesis of Mammalian Sperm},
  journal = {Physical Review Letters},
  volume  = {130},
  number  = {24},
  pages   = {248401},
  year    = {2023},
  doi     = {10.1103/PhysRevLett.130.248401}
}

@article{GomezNava2022,
  author  = {G{\'o}mez-Nava, Luis and Bon, Richard and Peruani, Fernando},
  title   = {Intermittent Collective Motion in Sheep Results from Alternating
             the Role of Leader and Follower},
  journal = {Nature Physics},
  volume  = {18},
  pages   = {1494--1501},
  year    = {2022},
  doi     = {10.1038/s41567-022-01769-8}
}

@article{Tunstrom2013,
  author  = {Tunstr{\o}m, Kolbj{\o}rn and Katz, Yael and Ioannou, Christos C.
             and Huepe, Cristi{\'a}n and Lutz, Matthew J.
             and Couzin, Iain D.},
  title   = {Collective States, Multistability and Transitional Behavior
             in Schooling Fish},
  journal = {PLoS Computational Biology},
  volume  = {9},
  number  = {2},
  pages   = {e1002915},
  year    = {2013},
  doi     = {10.1371/journal.pcbi.1002915}
}

@article{Datta2024,
  author  = {Datta, Agniva and Beta, Carsten and Gro{\ss}mann, Robert},
  title   = {Random Walks of Intermittently Self-Propelled Particles},
  journal = {Physical Review Research},
  volume  = {6},
  number  = {4},
  pages   = {043281},
  year    = {2024},
  doi     = {10.1103/PhysRevResearch.6.043281}
}

@article{Taktikos2011,
  author  = {Taktikos, Johannes and Zaburdaev, Vasily and Stark, Holger},
  title   = {Modeling a Self-Propelled Autochemotactic Walker},
  journal = {Physical Review E},
  volume  = {84},
  number  = {4},
  pages   = {041924},
  year    = {2011},
  doi     = {10.1103/PhysRevE.84.041924}
}

@article{Tweedy2016,
  author  = {Tweedy, Luke and Susanto, Olivia and Insall, Robert H.},
  title   = {Self-Generated Chemotactic Gradients---Cells Steering Themselves},
  journal = {Current Opinion in Cell Biology},
  volume  = {42},
  pages   = {46--51},
  year    = {2016},
  doi     = {10.1016/j.ceb.2016.04.003}
}

@article{dAlessandro2021,
  author  = {d'Alessandro, Julie and Barbier-Chebbah, Ana{\"i}s
             and Cellerin, Virginie and B{\'e}nichou, Olivier
             and M{\`e}ge, Ren{\'e}-Marc and Voituriez, Rapha{\"e}l
             and Ladoux, Beno{\^i}t},
  title   = {Cell Migration Guided by Long-Lived Spatial Memory},
  journal = {Nature Communications},
  volume  = {12},
  pages   = {4118},
  year    = {2021},
  doi     = {10.1038/s41467-021-24249-8}
}

@article{Tsori2004,
  author  = {Tsori, Yoav and de Gennes, Pierre-Gilles},
  title   = {Self-Trapping of a Single Bacterium in Its Own Chemoattractant},
  journal = {Europhysics Letters},
  volume  = {66},
  number  = {4},
  pages   = {599--602},
  year    = {2004},
  doi     = {10.1209/epl/i2003-10237-5}
}

@article{Grima2005,
  author  = {Grima, Ramon},
  title   = {Strong-Coupling Dynamics of a Multicellular Chemotactic System},
  journal = {Physical Review Letters},
  volume  = {95},
  number  = {12},
  pages   = {128103},
  year    = {2005},
  doi     = {10.1103/PhysRevLett.95.128103}
}

@article{Jin2017,
  author  = {Jin, Chenyu and Kr{\"u}ger, Christian and Maass, Corinna C.},
  title   = {Chemotaxis and Autochemotaxis of Self-Propelling Droplet Swimmers},
  journal = {Proceedings of the National Academy of Sciences of the United States of America},
  volume  = {114},
  number  = {20},
  pages   = {5089--5094},
  year    = {2017},
  doi     = {10.1073/pnas.1619783114}
}

@article{Hokmabad2022,
  author  = {Hokmabad, Babak Vajdi and Agudo-Canalejo, Jaime and Saha, Supravat
             and Golestanian, Ramin and Maass, Corinna C.},
  title   = {Chemotactic Self-Caging in Active Emulsions},
  journal = {Proceedings of the National Academy of Sciences of the United States of America},
  volume  = {119},
  number  = {24},
  pages   = {e2122269119},
  year    = {2022},
  doi     = {10.1073/pnas.2122269119}
}

@article{Sengupta2009,
  author  = {Sengupta, Ankush and van Teeffelen, Sven and L{\"o}wen, Hartmut},
  title   = {Dynamics of a Microorganism Moving by Chemotaxis in Its Own Secretion},
  journal = {Physical Review E},
  volume  = {80},
  number  = {3},
  pages   = {031122},
  year    = {2009},
  doi     = {10.1103/PhysRevE.80.031122}
}

@article{Romano2026,
  author  = {Romano, Jacopo and Gambassi, Andrea},
  title   = {Anomalous Diffusion and Run-and-Tumble Motion of a
             Chemotactic Particle in Low Dimensions},
  journal = {Physical Review Letters},
  volume  = {136},
  number  = {10},
  pages   = {107102},
  year    = {2026},
  doi     = {10.1103/zn4t-gv6y},
  eprint  = {2508.20756},
  archivePrefix = {arXiv},
  primaryClass  = {cond-mat.stat-mech}
}

@article{BarbierChebbah2022,
  author  = {Barbier-Chebbah, Alex and B{\'e}nichou, Olivier and Voituriez, Rapha{\"e}l},
  title   = {Self-Interacting Random Walks: Aging, Exploration, and
             First-Passage Times},
  journal = {Physical Review X},
  volume  = {12},
  number  = {1},
  pages   = {011052},
  year    = {2022},
  doi     = {10.1103/PhysRevX.12.011052}
}

@article{Kumar2010,
  author  = {Kumar, Niraj and Harbola, Upendra and Lindenberg, Katja},
  title   = {Memory-Induced Anomalous Dynamics: Emergence of Diffusion,
             Subdiffusion, and Superdiffusion from a Single Random Walk Model},
  journal = {Physical Review E},
  volume  = {82},
  number  = {2},
  pages   = {021101},
  year    = {2010},
  doi     = {10.1103/PhysRevE.82.021101}
}

@article{Narinder2018,
  author  = {Narinder, N. and Bechinger, Clemens and Gomez-Solano, Juan Ruben},
  title   = {Memory-Induced Transition from a Persistent Random Walk to
             Circular Motion for Achiral Microswimmers},
  journal = {Physical Review Letters},
  volume  = {121},
  number  = {7},
  pages   = {078003},
  year    = {2018},
  doi     = {10.1103/PhysRevLett.121.078003}
}

@article{Farutin2024,
  title = {Singular bifurcations and regularization theory},
  author = {Farutin, Alexander and Misbah, Chaouqi},
  journal = {Phys. Rev. E},
  volume = {109},
  issue = {6},
  pages = {064218},
  numpages = {13},
  year = {2024},
  month = {Jun},
  publisher = {American Physical Society},
  doi = {10.1103/PhysRevE.109.064218},
  url = {https://link.aps.org/doi/10.1103/PhysRevE.109.064218}
}

@article{Zhao2013,
  author  = {Zhao, Kun and others},
  title   = {Psl Trails Guide Exploration and Microcolony Formation
             in Pseudomonas aeruginosa Biofilms},
  journal = {Nature},
  volume  = {497},
  pages   = {388--391},
  year    = {2013},
  doi     = {10.1038/nature12155}
}

@article{Gelimson2016,
  author  = {Gelimson, Anatolij and Zhao, Kun and Lee, Calvin K.
             and Kranz, W. Till and Wong, Gerard C. L.
             and Golestanian, Ramin},
  title   = {Multicellular Self-Organization of P. aeruginosa
             due to Interactions with Secreted Trails},
  journal = {Phys. Rev. Lett.},
  volume  = {117},
  pages   = {178102},
  year    = {2016},
  doi     = {10.1103/PhysRevLett.117.178102}
}

@article{insall2022steering,
  author  = {Insall, Robert H. and
             Paschke, Peggy and
             Tweedy, Luke},
  title   = {Steering yourself by the bootstraps: how cells create their own gradients for chemotaxis},
  journal = {Trends in Cell Biology},
  volume  = {32},
  number  = {7},
  pages   = {585--596},
  year    = {2022},
  doi     = {10.1016/j.tcb.2022.02.007}
}

@article{meyer2023alignment,
  author  = {Meyer, Hugues and
             Rieger, Heiko},
  title   = {Alignment interaction and band formation in assemblies of autochemorepulsive walkers},
  journal = {Physical Review E},
  volume  = {108},
  number  = {3},
  pages   = {034604},
  year    = {2023},
  doi     = {10.1103/PhysRevE.108.034604}
}

@article{Michelin2023,
   author = "Michelin, Sébastien",
   title = "Self-Propulsion of Chemically Active Droplets", 
   journal= "Annual Review of Fluid Mechanics",
   year = "2023",
   volume = "55",
   number = "Volume 55, 2023",
   pages = "77-101",
   doi = "https://doi.org/10.1146/annurev-fluid-120720-012204",
   url = "https://www.annualreviews.org/content/journals/10.1146/annurev-fluid-120720-012204",
   publisher = "Annual Reviews",
   issn = "1545-4479",
   type = "Journal Article",
  }

@article{Moran2017,
   author = "Moran, Jeffrey L. and Posner, Jonathan D.",
   title = "Phoretic Self-Propulsion", 
   journal= "Annual Review of Fluid Mechanics",
   year = "2017",
   volume = "49",
   number = "Volume 49, 2017",
   pages = "511-540",
   doi = "https://doi.org/10.1146/annurev-fluid-122414-034456",
   url = "https://www.annualreviews.org/content/journals/10.1146/annurev-fluid-122414-034456",
   publisher = "Annual Reviews",
   issn = "1545-4479",
   type = "Journal Article",
  }

@article{hokmabad2021emergence,
  author  = {Hokmabad, Babak Vajdi and Dey, Ranabir and Jalaal, Maziyar
             and Mohanty, Devaditya and Almukambetova, Madina
             and Baldwin, Kyle A. and Lohse, Detlef and Maass, Corinna C.},
  title   = {Emergence of Bimodal Motility in Active Droplets},
  journal = {Phys. Rev. X},
  volume  = {11},
  pages   = {011043},
  year    = {2021},
  doi     = {10.1103/PhysRevX.11.011043}
}

@article{Howse2007,
  author  = {Howse, Jonathan R. and Jones, Richard A. L. and Ryan, Anthony J.
             and Gough, Tim and Vafabakhsh, Reza and Golestanian, Ramin},
  title   = {Self-motile colloidal particles: From directed propulsion to random walk},
  journal = {Phys. Rev. Lett.},
  volume  = {99},
  pages   = {048102},
  year    = {2007},
  doi     = {10.1103/PhysRevLett.99.048102}
}

@article{Saragosti2012,
  author  = {Saragosti, Jonathan and Silberzan, Pascal and Buguin, Axel},
  title   = {Modeling {E. coli} tumbles by rotational diffusion.
             Implications for chemotaxis},
  journal = {PLoS ONE},
  volume  = {7},
  pages   = {e35412},
  year    = {2012},
  doi     = {10.1371/journal.pone.0035412}
}

@article{Kruger2016,
  author  = {Kr{\"u}ger, Carsten and Kl{\"o}s, Gunnar
             and Bahr, Christian and Maass, Corinna C.},
  title   = {Curling Liquid Crystal Microswimmers:
             A Cascade of Spontaneous Symmetry Breaking},
  journal = {Phys. Rev. Lett.},
  volume  = {117},
  pages   = {048003},
  year    = {2016},
  doi     = {10.1103/PhysRevLett.117.048003}
}

@article{Berg1977,
title = {Physics of chemoreception},
journal = {Biophysical Journal},
volume = {20},
number = {2},
pages = {193-219},
year = {1977},
issn = {0006-3495},
doi = {https://doi.org/10.1016/S0006-3495(77)85544-6},
url = {https://www.sciencedirect.com/science/article/pii/S0006349577855446},
author = {H.C. Berg and E.M. Purcell}
}

@article{Hu2019,
  title     = {Chaotic Swimming of Phoretic Particles},
  author    = {Hu, Wei-Fan and Lin, Te-Sheng and Rafai, Salima and Misbah, Chaouqi},
  journal   = {Physical Review Letters},
  volume    = {123},
  number    = {23},
  pages     = {238004},
  year      = {2019},
  month     = dec,
  doi       = {10.1103/PhysRevLett.123.238004},
  publisher = {American Physical Society}
}

@article{hu2022,
  title     = {Spontaneous Locomotion of Phoretic Particles in Three Dimensions},
  author    = {Hu, Wei-Fan and Lin, Te-Sheng and Rafai, Salima and Misbah, Chaouqi},
  journal   = {Physical Review Fluids},
  volume    = {7},
  number    = {3},
  pages     = {034003},
  year      = {2022},
  doi       = {10.1103/PhysRevFluids.7.034003},
  publisher = {American Physical Society}
}

@article{Gou2025,
  title     = {A Computational Framework for Simulating Suspensions of Phoretic Particles},
  author    = {Gou, Zhe and Misbah, Chaouqi and Farutin, Alexander},
  journal   = {Journal of Fluid Mechanics},
  volume    = {1016},
  pages     = {A25},
  year      = {2025},
  doi       = {10.1017/jfm.2025.10282},
  publisher = {Cambridge University Press}
}

@article{Izri2014,
  title = {Self-Propulsion of Pure Water Droplets by Spontaneous Marangoni-Stress-Driven Motion},
  author = {Izri, Ziane and van der Linden, Marjolein N. and Michelin, S{\'e}bastien and Dauchot, Olivier},
  journal = {Phys. Rev. Lett.},
  volume = {113},
  issue = {24},
  pages = {248302},
  numpages = {5},
  year = {2014},
  month = {Dec},
  publisher = {American Physical Society},
  doi = {10.1103/PhysRevLett.113.248302},
  url = {https://link.aps.org/doi/10.1103/PhysRevLett.113.248302}
}

@article{Gouiller2021,
  title = {Two-dimensional numerical model of Marangoni surfers: From single swimmer to crystallization},
  author = {Gouiller, Cl{\'e}ment and Ybert, Christophe and Cottin-Bizonne, C{\'e}cile and Raynal, Florence and Bourgoin, Micka{\"e}l and Volk, Romain},
  journal = {Phys. Rev. E},
  volume = {104},
  issue = {6},
  pages = {064608},
  numpages = {11},
  year = {2021},
  month = {Dec},
  publisher = {American Physical Society},
  doi = {10.1103/PhysRevE.104.064608},
  url = {https://link.aps.org/doi/10.1103/PhysRevE.104.064608}
}

@ARTICLE{Yang2024,
       author = {{Yang}, Qianhong and {Jiang}, Maoqiang and {Picano}, Francesco and {Zhu}, Lailai},
        title = "{Shaping active matter from crystalline solids to active turbulence}",
      journal = {Nature Communications},
         year = 2024,
        month = apr,
       volume = {15},
          eid = {2874},
        pages = {2874},
          doi = {10.1038/s41467-024-46520-4},
archivePrefix = {arXiv},
       eprint = {2304.01593},
 primaryClass = {cond-mat.soft},
       adsurl = {https://scixplorer.org/abs/2024NatCo..15.2874Y}
}

@article{Suda2021,
  title = {Straight-to-Curvilinear Motion Transition of a Swimming Droplet Caused by the Susceptibility to Fluctuations},
  author = {Suda, Saori and Suda, Tomoharu and Ohmura, Takuya and Ichikawa, Masatoshi},
  journal = {Phys. Rev. Lett.},
  volume = {127},
  issue = {8},
  pages = {088005},
  numpages = {6},
  year = {2021},
  month = {Aug},
  publisher = {American Physical Society},
  doi = {10.1103/PhysRevLett.127.088005},
  url = {https://link.aps.org/doi/10.1103/PhysRevLett.127.088005}
}

@ARTICLE{Ziepke2022,
       author = {{Ziepke}, Alexander and {Maryshev}, Ivan and {Aranson}, Igor S. and {Frey}, Erwin},
        title = "{Multi-scale organization in communicating active matter}",
      journal = {Nature Communications},
         year = 2022,
        month = nov,
       volume = {13},
          eid = {6727},
        pages = {6727},
          doi = {10.1038/s41467-022-34484-2},
       adsurl = {https://scixplorer.org/abs/2022NatCo..13.6727Z}
}

\end{document}